\documentclass[11pt]{article}
\usepackage[utf8]{inputenc}
\usepackage[T1]{fontenc}
\usepackage{graphicx}
\usepackage{float}
\usepackage{longtable}
\usepackage{wrapfig}
\usepackage{rotating}
\usepackage[normalem]{ulem}
\usepackage{amsmath}
\usepackage{amssymb}
\usepackage{capt-of}
\usepackage{hyperref}
\usepackage{tikz}
\usetikzlibrary{arrows.meta,positioning,calc}
\usepackage[margin=2cm]{geometry}
\author{M. V. Falessi, Ph. Lauber, A. Bottino, S. Briguglio, G. Brochard, L. Chen,\\
Z. Qiu, T. Hayward-Schneider, A. Mishchenko, X. Wang and F. Zonca}
\date{\today}
\title{Predictive approach for Energetic particle transport in burning plasmas}
\hypersetup{
 pdfauthor={M. V. Falessi, Ph. Lauber, A. Bottino, S. Briguglio, G. Brochard, T.  Hayward-Schneider, X. Wang, F. Zonca},
 pdftitle={Advanced Energetic Particle Transport model},
 pdfkeywords={},
 pdfsubject={},
 pdfcreator={Emacs 28.1 (Org mode 9.7.39)}, 
 pdflang={English}}
\begin{document}
\maketitle
\begin{abstract}
\label{sec:orgf66ab54}
Predicting energetic-particle transport on the energy confinement time scale is a fundamental challenge in burning plasma physics, owing to the self-consistent interplay between resonant wave–particle interactions, the nonlinear evolution of fluctuation spectra, and the resulting modifications of particle distribution functions. Building on the phase-space zonal structure transport theory and the concept of Zonal State as a renormalized nonlinear plasma equilibrium, we formulate a unified approach to energetic-particle transport in which the essential physics of this interplay can be retained at different levels of approximation. The resulting hierarchy encompasses fully nonlinear gyrokinetics, the Dyson–Schr\"odinger description of coherent mesoscopic dynamics, and reduced statistical transport models, including the quasilinear limit. Numerical diagnostics of phase-space zonal structures and the corresponding phase-space fluxes are presented for HMGC, ORB5 and GTC, while the EPCoM infrastructure provides a common representation of particle distributions for coupling different numerical descriptions. Within this theoretical framework, the ATEP transport solver enables the evolution of phase-space zonal structures using different closures for fluctuation-induced transport in the presence of sources and collisions. The present approach provides a systematic basis for assessing the applicability of reduced transport descriptions and for developing predictive models of the self-consistent evolution of burning plasmas on long time scales.
\end{abstract}
\section{Introduction}
\label{sec:orgc6f143e}

Predicting energetic-particle (EP) confinement is essential for understanding burning plasmas, where fusion-born alpha particles sustain plasma heating. Resonant interactions with Alfv\'enic fluctuations can redistribute EPs and modify their energy deposition, while the evolving distribution feeds back on fluctuation stability and nonlinear dynamics~\cite{chen2016physics,zonca2015nonlinear}. This interplay requires a transport description that retains the relevant phase-space gradients and accounts for coherent, nonlocal redistribution, including mesoscopic dynamics that cannot generally be represented by local radial diffusion.

Conventional thermal-plasma transport theories typically evolve a slowly varying Maxwellian background consistently wit  nonlinear gyrokinetics~\cite{frieman1982nonlinear,abel2013multiscale}. For EPs, non-Maxwellian distributions and resonant transport motivate a more general description of both equilibrium and its evolution. The seminal transport formulation of Ref.~\cite{falessi2019} established the role of Phase Space Zonal Structures (PSZS) in this generalization. This approach was subsequently formalized in Ref.~\cite{Falessi_2023_njp} through the concept of the Zonal State (ZS), a renormalized nonlinear plasma equilibrium comprising the full orbit-averaged zonal distribution and the associated Zonal Fields (ZFs). The particle distribution includes both the PSZS and the orbit-averaged deviations about them, which characterize an ensemble of neighboring nonlinear equilibria. The resulting framework couples the orbit-averaged distribution to quasineutrality and vorticity equations, consistently accounting for symmetry-breaking fluctuations, sources, and collisions. It recovers conventional transport descriptions in appropriate limits while retaining finite-orbit-width effects and phase-space structures. 

From this perspective, transport can be interpreted as the evolution of a sequence of neighboring nonlinear plasma equilibria, i.e. ZS, on both mesoscopic and macroscopic time scales. The fluctuation spectrum evolves consistently with the instantaneous ZS and, in turn, contributes to its subsequent evolution through the nonlinear phase-space fluxes. This feedback is particularly important for weakly collisional energetic particles, for which the cumulative effect of resonant wave–particle interactions may produce substantial deviations from the distribution functions obtained by balancing sources and collisions alone. The challenge of predictive transport modelling is, therefore, to retain the essential physics of this feedback while reducing the dimensionality and computational complexity of the underlying nonlinear gyrokinetic description.

We connect this formal framework to numerical diagnostics and reduced transport modelling. Starting from the PSZS governing equation of Ref.~\cite{Falessi_2023_njp}, we organize a hierarchy ranging from fully nonlinear gyrokinetics to Dyson-Schr\"odinger and quasilinear descriptions. 
We present dedicated diagnostics in HMGC, ORB5, XTOR-K and GTC, including comparisons between the measured distribution evolution and the corresponding flux divergence. We also introduce EPCoM~\cite{BrochardEPCoM2026}, which reconstructs, maps, and exchanges orbit-averaged distributions between different numerical representations. These capabilities connect nonlinear simulations to the ATEP transport solver~\cite{Lauber_2024}, which advances PSZS using transition-matrix, Fokker-Planck, and other reduced descriptions. Initializing nonlinear calculations from the same orbit-averaged distribution enables systematic comparisons of fluxes and subsequent evolution, supporting the assessment of reduced models for transport-time-scale studies.

Section~\ref{sec:org5e36dfe} presents the PSZS governing equations
and the hierarchy of transport models. Section~\ref{sec:org6959246}
describes PSZS diagnostics in nonlinear simulations and illustrates
how EPCoM enables cross-code comparisons. Section~\ref{sec:org3771ec2}
presents ATEP and the reduced models it uses to evolve the PSZS.
Section~\ref{sec:org4d9a190} summarizes the main findings, and
Appendix~\ref{sec:appendix-quasi-linear-fluxes} derives the
quasilinear expressions for the PSZS fluxes.

\section{Theoretical framework}
\label{sec:org5e36dfe}
\subsection{Governing equations}
\label{sec:orgb677ea7}
\label{sec:equations}

In Ref.~\cite{Falessi_2023_njp}, the ZS was introduced as a renormalized nonlinear plasma equilibrium consistent with a finite fluctuation level. It comprises the orbit-averaged zonal distribution, including the PSZS \cite{zonca2015nonlinear} and the orbit-averaged deviations about them, together with the associated zonal electromagnetic fields (ZFs), consistently with Eq.~\eqref{eq:ds_decomposition}. The corresponding governing equations couple the PSZS evolution to quasineutrality and vorticity equations, so that the macro-/meso-scale equilibrium evolves self-consistently with symmetry-breaking fluctuations, sources, and collisions.

For each species, the PSZS governing equation can be readily derived from nonlinear gyrokinetic equations as described in Ref.~\cite{Falessi_2023_njp}, using the action-like phase-space coordinates \((\theta,\phi,P_{\phi},\mathcal{E},\mu)\), which are convenient for describing single-particle motion in the axisymmetric equilibrium magnetic field, although this choice is not strictly required. Here, \(\theta\) and \(\phi\) are the poloidal and toroidal angles, \(P_{\phi}\) is the canonical toroidal momentum, \(\mathcal{E}\) is the particle energy per unit mass, and \(\mu\) is the magnetic moment per unit mass. After extracting the toroidally symmetric component, averaging along these orbits and retaining the macro-/mesoscopic component, the PSZS is described by $\overline{F_0}^{(O)}(P_\phi,\mathcal{E},\mu;t)$. Its governing equation expresses the balance between fluctuation-induced fluxes in $(P_{\phi},\mathcal{E})$ space at fixed $\mu$, and orbit-averaged sources and collisions:

\begin{equation}
\label{eq:3} \frac{\partial}{\partial t}\overline{F_{0}}^{(O)}+\frac{1}{\tau_{b}}\left[\frac{\partial}{\partial P_{\phi}}\overline{\left(\tau_{b}\delta\dot{P}_{\phi}\delta F\right)_{z}}^{(O)}+\frac{\partial}{\partial\mathcal{E}}\overline{\left(\tau_{b}\delta\dot{\mathcal{E}}\delta F\right)_{z}}^{(O)}\right]_{S}=\overline{C}_{S}^{(O)}+\overline{S}_{S}^{(O)}.
\end{equation}Here \(\delta F=F-\overline{F_0}^{(O)}\) is the deviation of the distribution function from the orbit-averaged \(F_0\). The superscript \((O)\) denotes averaging over one complete bounce or transit period along an unperturbed equilibrium orbit, while \(\delta\dot{P}_{\phi}\) and \(\delta\dot{\mathcal{E}}\) are the fluctuation-induced rates of change of canonical toroidal momentum and energy per unit of mass, respectively. The subscript \(z\) denotes the toroidally symmetric component of a given quantity, and
\[ \tau_b \equiv \oint \frac{d\theta}{\dot{\theta}_0\!\left(P_{\phi},\mu,\mathcal{E};\theta\right)},
\]
where \(\tau_b\) is the bounce/transit time, \(\oint\) denotes the integral over one complete bounce or transit orbit and \(\dot{\theta}_0\) is the unperturbed poloidal angular velocity. Finally, the subscript \(S\) denotes a spatio-temporal filter retaining only macro-/mesoscopic components, whereas \(C\) and \(S\) on the right-hand side denote the collisional and source terms, respectively. The macroscopic component describes the evolution of equilibrium-scale profiles, while the mesoscopic component retains structures on intermediate radial scales that can be produced by resonant wave-particle interactions and nonlinear dynamics. The microscopic residual includes variations on Larmor-radius or drift-orbit-width scales and on fast hydrodynamic time scales. The choice of filter depends on the dynamics of interest. The resulting slow, orbit-averaged zonal component defines the PSZS. In Ref.~\cite{Falessi_2023_njp}, we showed that, as implied by guiding-center theory \cite{cary2009hamiltonian}, the PSZS must be consistent with a Chew-Goldberger-Low (CGL) pressure tensor form on macroscopic scales, while on shorter scales its structure is determined by resonant dynamics. This feature can be exploited to construct an evolving control variate for nonlinear gyrokinetic $\delta F$ simulations, reducing the statistical noise associated with nonlinear particle redistribution, as discussed in Sec.~\ref{sec:orb5-pszs-calculation}.

\begin{figure}[htbp]
\centering
\includegraphics[width=\textwidth]{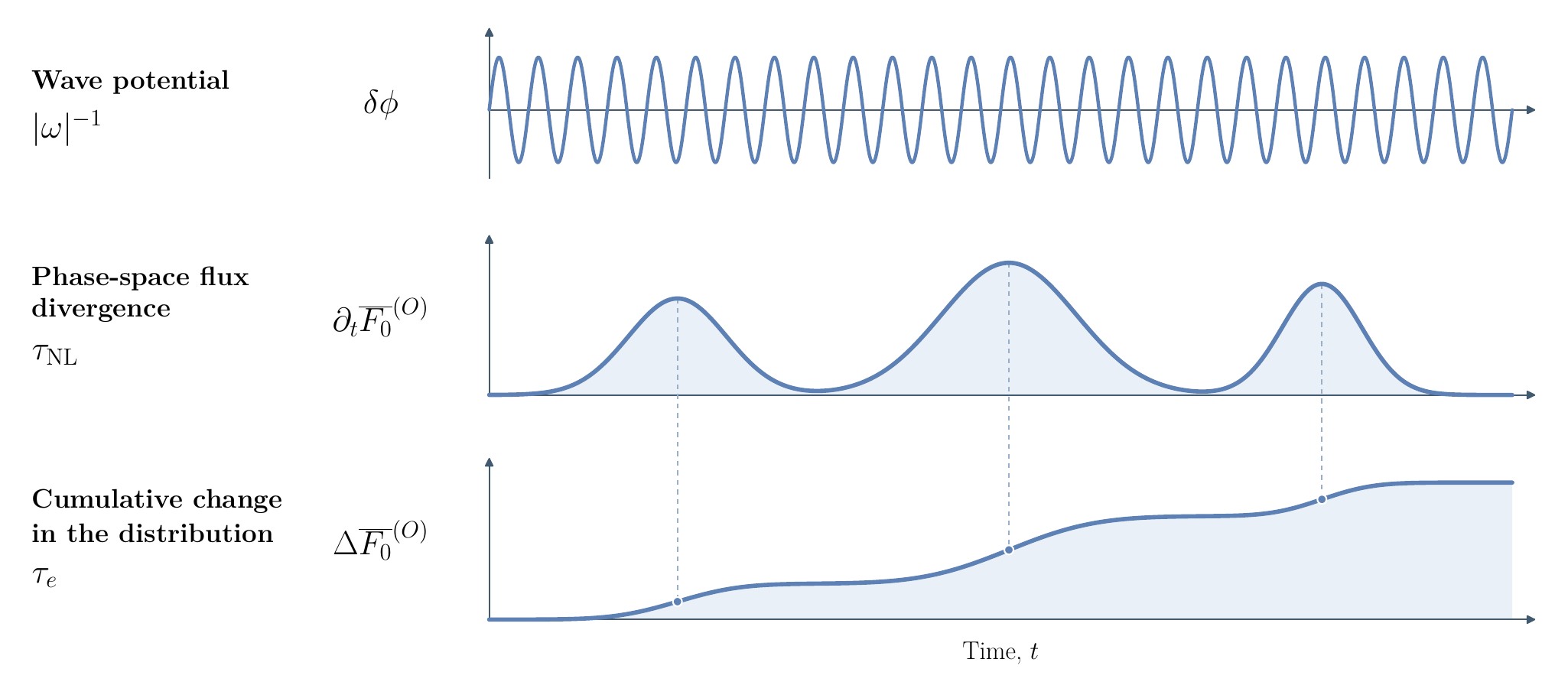}
\caption{Schematic representation of the characteristic time scales
involved in fluctuation-induced PSZS evolution. From top to bottom:
the fast oscillations of the fluctuating potential $\delta\phi$,
the nonlinear evolution of the PSZS associated with the divergence
of phase-space fluxes, and the cumulative modification of the
orbit-averaged distribution function. In the absence of sources
and collisions, the latter is obtained by time integration of
$\partial_t\overline{F_0}^{(O)}$, consistently with Eq.~\eqref{eq:3}.
The dashed vertical lines highlight the contribution of individual
mesoscopic redistribution events to the long-time evolution of
the distribution function.}
\label{fig:pszs_time_scales}
\end{figure}

Following Ref.~\cite{Falessi_2023_njp}, Eq.~\eqref{eq:3} can be obtained from the nonlinear gyrokinetic equation in conservative form by separating the unperturbed guiding-center motion from the fluctuation-induced phase-space velocity and extracting the toroidally symmetric component. Within the adopted ordering for the evolution of the reference magnetic equilibrium, no additional closure approximation is introduced in obtaining Eq.~\eqref{eq:3} from the conservative gyrokinetic equation. By construction, PSZSs evolve only through collisions, sources, and nonlinear phase-space fluxes. Ref.~\cite{Falessi_2023_njp} also discusses the self-consistent evolution of the ZS in the absence of symmetry-breaking perturbations, providing the equations needed to study nonlinear Energetic-particle-induced Geodesic Acoustic Mode (EGAM) dynamics. Since by construction Eq.~\eqref{eq:3} contains no linear propagator, the fast spatio-temporal scales associated with collisionless damping are filtered out of $\overline{F_0}^{(O)}$. The slow character of the PSZS evolution is therefore defined with respect to the characteristic time of collisionless relaxation. In the typical ordering $|\omega|^{-1}\ll\tau_{\rm NL}\ll\tau_e$, the PSZS can evolve on the nonlinear time scale $\tau_{\rm NL}$. As illustrated schematically in Fig.~\ref{fig:pszs_time_scales}, the cumulative effect of successive mesoscopic redistribution events can contribute to the evolution of the particle distribution function on the energy confinement time scale $\tau_e$. This makes it a natural choice for the renormalized equilibrium distribution function. % Consistently, Ref.~\cite{falessi2019} showed that standard transport equations can be derived from the same relation. While standard thermal transport theories are usually formulated through a multi-scale asymptotic expansion~\cite{abel2013multiscale} and assume a slowly evolving Maxwellian background and transport ordering, the PSZS framework recovers this limit and generalizes it to energetic-particle transport.

\subsection{PSZS and transport in Fusion Plasmas}
\label{sec:org3605332}
As briefly noted in the previous section, in fusion-plasma transport studies, a slowly evolving equilibrium is typically assumed and can be justified through a multiscale asymptotic expansion of nonlinear gyrokinetics \cite{frieman1982nonlinear,abel2013multiscale}. In conventional descriptions of thermal plasmas, this equilibrium is taken to be Maxwellian for all species; transport is then described by 1-D advection-diffusion equations, with fluxes computed using various models and algorithms, such as those implemented in ETS, JINTRAC and TRANSP~\cite{Coster2010ETS,Romanelli2014JINTRAC,Pankin2025TRANSP}.

\begin{figure}[!t]
\centering
\begin{tikzpicture}[
    font=\small,
    box/.style={
        draw=blue!60!black,
        rounded corners=4pt,
        thick,
        align=center,
        text width=3.8cm,
        minimum height=1.25cm,
        inner sep=5pt
    },
    sidebox/.style={
        draw=orange!80!black,
        rounded corners=4pt,
        thick,
        align=center,
        text width=3.3cm,
        minimum height=1.1cm,
        inner sep=5pt
    },
    arrow/.style={
        -{Latex[length=2.5mm]},
        very thick,
        red!70!black
    },
    dashedarrow/.style={
        -{Latex[length=2.5mm]},
        thick,
        dashed,
        orange!80!black
    }
]

% PSZS transport loop
\node[box] (input) at (0,3.0) {
\textbf{Current Zonal State}\\
\footnotesize PSZS and ZFs at $t$
};

\node[box] (stab) at (4.5,1.3) {
\textbf{Linear properties}\\
\footnotesize Spectrum, mode structure
};

\node[box,text width=4cm] (closure) at (4.5,-1.3) {
\textbf{Fluctuation dynamics}\\
\footnotesize DSM, wave kinetics, \ldots
};

\node[box,text width=4cm] (flux) at (0,-3.0) {
\textbf{Phase-space fluxes}\\
\footnotesize Nonlinear, quasilinear, \ldots
};

\node[box] (transport) at (-4.5,-1.3) {
\textbf{PSZS transport}\\
\footnotesize Sources and collisions
};

\node[box] (updated) at (-4.5,1.3) {
\textbf{Updated Zonal State}\\
\footnotesize PSZS and ZFs at $t+\Delta t$
};

% Main arrows
\draw[arrow] (input) to[bend left=15] (stab);
\draw[arrow] (stab) -- (closure);
\draw[arrow] (closure) to[bend left=15] (flux);
\draw[arrow] (flux) to[bend left=15] (transport);
\draw[arrow] (transport) -- (updated);
\draw[arrow] (updated) to[bend left=15] (input);

% Optional feedback for self-consistent fluctuation dynamics
\draw[arrow,blue!60!black,densely dotted] (flux.north) |-
    node[pos=0.75,above,font=\footnotesize] {EP feedback} (closure.west);

% GK restart / validation branch
\node[sidebox] (gk) at (8.8,2.0) {
\textbf{Global GK simulation}\\
\footnotesize ORB5, GTC
};

\node[sidebox] (diag) at (8.8,0.0) {
\textbf{PSZS diagnostics}\\
\footnotesize Fluxes and spectra
};

\node[sidebox] (vv) at (8.8,-2.0) {
\textbf{V\&V}\\
\footnotesize Model comparison
};

% Coupling / validation arrows routed outside the main loop
\coordinate (toproute) at (0,4.45);
\coordinate (bottomroute) at (0,-4.45);

% Restart branch: go above the PSZS loop
\draw[dashedarrow] (updated.north) |- (toproute) -| (gk.north);

% GK diagnostic chain
\draw[dashedarrow] (gk.south) -- (diag.north);
\draw[dashedarrow] (diag.south) -- (vv.north);

% Validation feedback: go below the PSZS loop
\draw[dashedarrow] (vv.south) |- (bottomroute) -| (flux.south);
\end{tikzpicture}
\caption[PSZS transport workflow]{Schematic representation of a PSZS-based transport workflow.
Fluctuation dynamics can be described by nonlinear radial envelopes in the Dyson--Schr\"odinger model (DSM), wave kinetics, mode energy evolution or prescribed saturation.
The phase-space fluxes can be obtained from the nonlinear particle response or approximated using transition matrices, Fokker--Planck models or quasilinear theory.
At fixed $\mu$, their divergence enters the conservative PSZS evolution equation along with sources and collisions.
The dotted arrow indicates EP feedback when the fluctuation amplitudes evolve self-consistently.
The dashed branch compares model predictions with fully nonlinear global gyrokinetic simulations (e.g., ORB5 or GTC~\cite{qin1998gyrokinetic,Lanti2020ORB5}) started from the updated Zonal State.}
\label{figcode_cycle}
\end{figure}
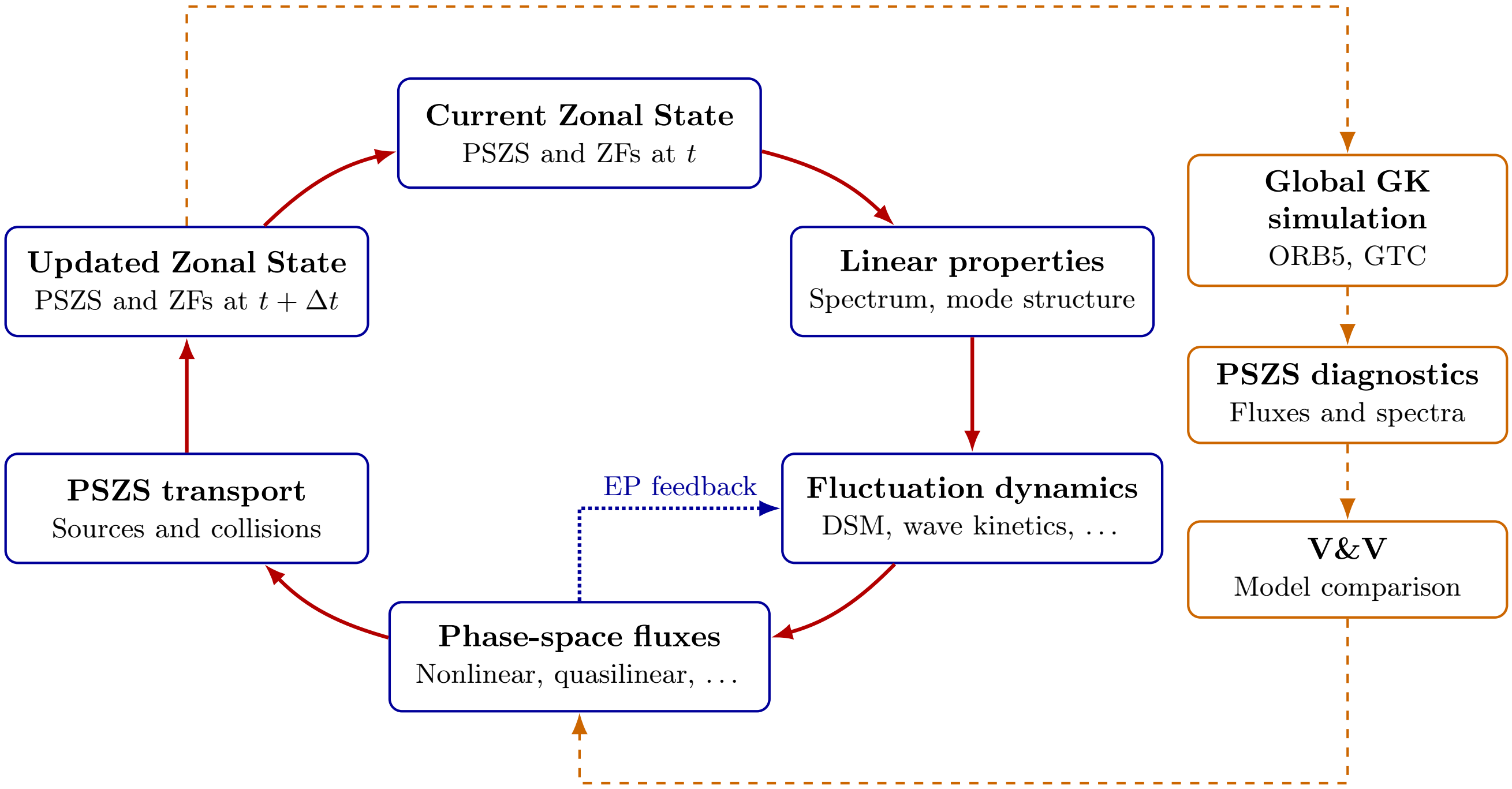

When dealing with Energetic Particles (EPs) and, more generally, with burning plasmas, our previous works have suggested that the concept of plasma transport should be generalized and, consistently, so should the notion of equilibrium. In Ref.~\cite{falessi2019}, we showed that the renormalized distribution function to be considered is described by the PSZS. A distinctive feature of this formulation is that it generalizes conventional multiscale transport theory by allowing the nonlinear equilibrium to evolve self-consistently with fluctuations on the nonlinear time scale. The usual transport equations can be recovered in the appropriate limits by taking moments of the PSZS governing equation. At the same time, the evolution of EPs is coupled self-consistently to thermal-plasma transport and the dynamics of ZFs, providing the basis for a transport description of burning plasmas. Accordingly, as sketched in Fig.~\ref{figcode_cycle}, a PSZS-based workflow generalizes conventional transport schemes by evolving the ZS in the higher-dimensional (phase) space where the PSZS is defined. As described previously, this formulation is particularly relevant when mesoscopic transport cannot be neglected. Analytical studies have shown that mesoscopic dynamics is a generic feature of Alfvénic-fluctuation-driven transport and, more broadly, of regimes with significant electromagnetic effects.
Motivated by the theoretical framework outlined above, some of the authors developed ATEP~\cite{Lauber_2024}, a phase-space-resolved transport model for EPs, as a first step toward a PSZS-based transport framework. Given the PSZS at a given time, ATEP evaluates the stability of Alfvénic fluctuations and computes the associated phase-space fluxes consistently with the fluctuation amplitude. In conventional transport workflows, codes such as JINTRAC or ETS provide the transport backbone, while reduced models such as QuaLiKiz supply the turbulent fluxes required by the transport solver. ATEP combines these roles by providing the transport framework for the ZS evolution, while receiving fluctuation stability, mode structures, and the corresponding phase-space fluxes from the EP workflow~\cite{Popa2024EPStabilityWF}. This workflow can be operated either with  LIGKA analysis~\cite{Lauber_2007} or with the ballooning-space module based on the FALCON framework and its extension to Alfvén-eigenmode calculations~\cite{falessi_2020pol,falessi2019shear,Wei2024TAE}. The latter provides a complementary approach based on the ballooning representation, allowing a fast and accurate determination of the relevant spatial and temporal scales, including the continuous-spectrum structure, local mode properties, and parallel mode structure needed by the reduced transport model.

A key advantage enabled by a PSZS-based transport workflow is to use the ZS evolved by ATEP as the initial condition for a subsequent nonlinear gyrokinetic simulation thus permitting the description of very long time-scales not accessible otherwise. This coupling can be implemented either within individual codes or through a dedicated infrastructure summarized in Sec.~\ref{sec:EPcom}. As indicated by the dashed branch in Fig.~\ref{figcode_cycle}, this provides a natural route for verification and validation of both the reduced transport model and nonlinear gyrokinetic codes. Starting from the same ZS, a nonlinear gyrokinetic calculation can independently diagnose the fluctuation spectra, mode structures, phase-space fluxes, and subsequent evolution of $\overline{F}^{(O)}_{0}$, which can then be compared with the corresponding ATEP predictions. In this way, the transport-level PSZS evolution can be linked to higher-fidelity gyrokinetic simulations, enabling long-time-scale studies in the spirit of workflows based on codes such as Ref. \cite{Barnes2010TRINITY}, but without assuming a Maxwellian form for the evolving particle distribution.
\subsection{Hierarchical approach}
\label{sec:org44c959f}

The PSZS governing equation, Eq.~\eqref{eq:3}, provides a common framework
for describing transport on the energy confinement time scale with
different levels of approximation. The problem of reducing the
computational complexity of the nonlinear gyrokinetic system is then
that of consistently describing the mutual dependence of the fluctuation
spectrum and the evolving ZS. On the one hand, the
fluctuation-induced phase-space fluxes determine the evolution of
the PSZS; on the other hand, the modified distribution functions and
the associated ZFs determine the plasma response
to subsequent fluctuations. This feedback must be retained for transport
to be predictive, even when individual transport events are described
by reduced models.

To retain this essential feedback at different levels of approximation,
we distinguish three levels of description. Fully nonlinear global
gyrokinetics provides the reference for the coupled evolution of the
ZS and the fluctuations. The Dyson--Schr\"odinger transport model
(DSM) of Ref.~\cite{zonca_2021} couples nonlinear radial envelopes
to a renormalized particle response, retaining coherent mesoscopic
transport. Further reductions allow the PSZS to be evolved over
transport time scales, for example by combining quasilinear fluxes
with prescribed fluctuation amplitudes or mixing-length estimates
of those amplitudes.

\begin{samepage}
\setlength{\emergencystretch}{1em}
In the following subsections, we first discuss the two complementary
reductions underlying the DSM, namely the nonlinear radial envelope
equations~(Sec.~\ref{sec:ds_radial_envelopes}) and the renormalized
particle response~(Sec.~\ref{sec:ds_particle_response}). We then
examine further reductions of the fluctuation dynamics and phase-space
fluxes~(Sec.~\ref{sec:ds_reduced_models}).\par
\end{samepage}

\subsubsection{Nonlinear radial envelope equations}
\label{sec:ds_radial_envelopes}

We consider the nonlinear gyrokinetic equation coupled to
quasineutrality, vorticity and zonal electromagnetic field equations
\cite{chen2016physics,zonca_2021,Falessi_2023_njp}.
For the description of drift Alfv\'en wave (DAW) fluctuations driven
by EPs, a particularly useful asymptotic ordering is
\begin{equation}
  |\gamma_{Ln}|\sim\tau_{\mathrm{NL}n}^{-1}
  \ll |\omega_n| ,
  \label{eq:ds_ordering}
\end{equation}
where $\omega_n$, $\gamma_{Ln}$ and $\tau_{\mathrm{NL}n}$ denote
the characteristic frequency, linear growth/damping rate and nonlinear
time scale of the fluctuation with toroidal mode number $n$.
This ordering permits a reduction of the dimensionality of the field
equations: the parallel mode structure can be calculated from the
linearized equations about the instantaneous reference equilibrium,
while its radial envelope is determined by the nonlinear dynamics.
The underlying assumption is that, for the branch considered, the
parallel structure adjusts on a time scale that is short compared with that
of nonlinear envelope evolution, and that nonlinearities do not
invalidate the separation of these scales.
At moderate and high $n$, the ballooning representation makes this
separation particularly transparent.

Following Ref.~\cite{zonca_2021}, the two
independent field variables in ballooning space can be written as
\begin{equation}
 \frac{e}{T_{0i}}
 \begin{pmatrix}
  \delta\hat\psi_n(r,\vartheta,t)\\
  \delta\hat\phi_{\parallel n}(r,\vartheta,t)
 \end{pmatrix}
 =
 A_n(r,t)e^{iS_n(r,t)}
 \begin{pmatrix}
  \hat e_{n1}(r,t)y_{1nL}(r,\vartheta,t)\\
  \hat e_{n2}(r,t)y_{2nL}(r,\vartheta,t)
 \end{pmatrix} .
 \label{eq:ds_ballooning}
\end{equation}
Here, $\nabla_\parallel\delta\psi=-c^{-1}\partial_t\delta A_\parallel$,
$\delta\phi_\parallel=\delta\phi-\delta\psi$,
$\vartheta$ is the extended ballooning coordinate, $A_n$ and $S_n$
are the radial envelope and eikonal, respectively,
$\hat{\boldsymbol e}_n$ is the polarization vector, and $y_{1nL}$
and $y_{2nL}$ are the normalized linear parallel structures
computed for the instantaneous reference equilibrium.
The compressional magnetic response is consistently eliminated
using perpendicular pressure balance in the formulation of
Ref.~\cite{zonca_2021}. The local radial wave number and
frequency are $k_{nr}=\partial_rS_n$ and
$\omega_n=-\partial_tS_n$, respectively.
The solvability condition obtained by projecting the field equations
onto the linear parallel structures is
\begin{equation}
 D_n A_ne^{iS_n}
 =\hat{\boldsymbol e}_n^\dagger\boldsymbol{\mathcal F}_n,
 \qquad
 D_n=\hat{\boldsymbol e}_n^\dagger\,
     \boldsymbol D\,\hat{\boldsymbol e}_n
     =D_{Rn}^{(0)}+D_{Rn}^{(1)}+iD_{An}^{(1)}+\cdots ,
 \label{eq:ds_solvability}
\end{equation}
where $\boldsymbol D$ is the linear dispersion matrix and
$\boldsymbol{\mathcal F}_n$ represents the nonlinear terms (and
possible external forcing). The leading-order local dispersion
relation $D_{Rn}^{(0)}(r,t,k_{nr},\omega_n)=0$ defines a branch
$\omega_n=\bar\Omega_n(k_{nr},r,t)$, while the first-order
terms account for the small corrections to the real frequency
and for growth or damping. In the generalized fishbone-like
dispersion relation (GFLDR) formulation, the linear and nonlinear
contributions can be identified explicitly
\cite{chen2016physics,zonca_2021}:
\begin{align}
 &D_{Rn}^{(0)}+D_{Rn}^{(1)}+iD_{An}^{(1)}
 =\delta\overline W_f^{L}+\delta\overline W_k^{L}
       -i\Lambda^{L},\\
 &e^{-iS_n}\hat{\boldsymbol e}_n^\dagger
       \boldsymbol{\mathcal F}_n/A_n
 =i\Lambda^{\mathrm{NL}}
   -\delta\overline W_f^{\mathrm{NL}}
   -\delta\overline W_k^{\mathrm{NL}}+e^{-iS_n}\hat{\boldsymbol e}_n^\dagger
           \boldsymbol{\mathcal F}_{\mathrm{ext},n}/A_n .
 \label{eq:ds_gfldr}
\end{align}
Here $\Lambda$ is the generalized inertia and
$\delta\overline W_f$, $\delta\overline W_k$ are the fluid and
kinetic potential energy contributions, respectively.
The nonlinear terms are defined relative to the reference
distribution and fields used to evaluate the linear dispersion,
so that a renormalization of the reference state must not be
counted again as an explicit nonlinear correction.

The radial envelope evolution follows from the asymptotic
expansion of Eq.~\eqref{eq:ds_solvability} about the real local
dispersion relation, retaining radial propagation and wave-packet
dispersion at the order at which nonlinear interactions enter.
For illustration, in the local limit of frozen dispersion
coefficients and polarization, and for a simple root
$\partial_{\omega_n}D_{Rn}^{(0)}\ne 0$, the resulting
equation has the form
\begin{align}
 &\left[
  iD_{\omega n}(\partial_t+v_{gn}\partial_r)
  -\frac{1}{2}D_{kkn}\partial_r^2
  +D_{Rn}^{(1)}+iD_{An}^{(1)}
  \right]A_n
  =e^{-iS_n}\hat{\boldsymbol e}_n^\dagger
          \boldsymbol{\mathcal F}_n ,
 \label{eq:ds_envelope_local}\\
 &D_{\omega n}=\frac{\partial D_{Rn}^{(0)}}{\partial\omega_n},
 \qquad
 D_{kkn}=\frac{\partial^2 D_{Rn}^{(0)}}{\partial k_{nr}^2},
 \nonumber\\
 &v_{gn}=-\frac{1}{D_{\omega n}}
                   \frac{\partial D_{Rn}^{(0)}}{\partial k_{nr}} .
 \nonumber
\end{align}
Equation~\eqref{eq:ds_envelope_local} displays the principal
terms responsible for the nonlinear Schr\"odinger-like character
of the envelope equation; it is not the full equation in a
nonuniform and evolving toroidal plasma. For quantitative
applications, the divergence of the radial wave-action flux
and the terms associated with variations of dispersion coefficients
and polarization have to be retained consistently with
Eq.~(10) of Ref.~\cite{zonca_2021}. The second radial derivative
is essential: neglecting wave-packet dispersion yields the
amplitude-phase propagation equation underlying the usual
wave-kinetic limit, whereas retaining it allows for wave-packet
focusing, defocusing and back-scattering, as well as coherent
structure formation associated with EP avalanches
\cite{chen2016physics,zonca_2021}.
Thus, the use of linear parallel structures does not imply
a fixed linear eigenmode structure in the radial direction.

More generally, the projected nonlinear term is of the form
[Eq.~(13) of Ref.~\cite{zonca_2021}]
\begin{equation}
 e^{-iS_n}\hat{\boldsymbol e}_n^\dagger
  (\boldsymbol{\mathcal F}_n-\boldsymbol{\mathcal F}_{\mathrm{ext},n})
 ={}(\mathcal C_{n,0}+\mathcal C_{0,n})
                \circ A_n A_z +\sum_{\substack{n'+n''=n\\n',n''\ne0}}
       \mathcal C_{n',n''}\circ A_{n'}A_{n''} .
 \label{eq:ds_mode_coupling}
\end{equation}
Here $A_z$ symbolically denotes the zonal-field envelopes and
$\circ$ the action of nonlinear coupling operators, which need
not be local in radius or time. The first term includes mediation
of nonlinear interactions by zonal structures; the remaining
terms describe coupling between symmetry-breaking fluctuations.
The envelope formulation so far does not require the neglect of
these couplings. It is therefore more general than the reduced
DSM discussed below.

\subsubsection{Renormalized particle response and Dyson reduction}
\label{sec:ds_particle_response}

The second reduction concerns the nonlinear particle response.
Consistently with Sec.~\ref{sec:equations} and Eqs.~(6), (8)--(10) and (24) of
Ref.~\cite{Falessi_2023_njp}, in constants-of-motion space one has
\begin{equation}
 \begin{alignedat}{2}
 & F = \overline{F_z}^{(O)}+\delta\widetilde F_z+\sum_{n\ne0}\delta F_n ,
 &\qquad & \overline{F_z}^{(O)} = \overline{F_0}^{(O)}+\delta\overline{F_z}^{(O)},\\
 & \overline{F_0}^{(O)} = [\overline{F_z}^{(O)}]_S ,
 & & [\delta\overline{F_z}^{(O)}]_S = 0 .
 \end{alignedat}
 \label{eq:ds_decomposition}
\end{equation}
The orbit average of $\delta\widetilde F_z$ vanishes.
The distribution $\overline{F_z}^{(O)}$ characterizes the instantaneous
orbit-averaged member of the ensemble of neighboring nonlinear
equilibria, corresponding, in the drift/banana-center
representation and with the appropriate pull-back, to $F_0^*$
of Eq.~(24) in Ref.~\cite{zonca_2021}.
Its macro-/mesoscopic component $\overline{F_0}^{(O)}$ is the
PSZS of Eq.~\eqref{eq:3}. Here $\delta\overline{F_z}^{(O)}$
denotes the residual removed by the filter $[\cdot]_S$.\footnote{In discussing the numerical diagnostics of Sec.~\ref{sec:org6959246}, we often use the term PSZS for the instantaneous zonal response averaged along equilibrium orbits, since a detailed treatment of the additional spatio-temporal scale separation is beyond the scope of the present work.}
The ZFs must be evolved consistently with the zonal
particle response to determine the ZS. In applications
such as EP-driven avalanches, it may be necessary to retain
the evolution of $\overline{F_z}^{(O)}$ as a whole on the nonlinear time
scale, rather than to average over the individual transport
events before evaluating the particle response.

The structure of the Dyson reduction can be illustrated directly
in the conservative formulation underlying Eq.~\eqref{eq:3}.
For this purpose, given an arbitrary phase-space field $H$, let
$\mathsf{P}_{O} H\equiv \overline{H_z}^{(O)}$ denote the equilibrium
orbit-average of its toroidally symmetric component, without
the additional spatio-temporal filter $[\cdot]_S$.
Let $\mathcal L_0$ be the unperturbed orbit operator and let
$\mathcal L_{\delta,n}$ denote the $n$th Fourier component
of the fluctuation-induced phase-space advection operator in
conservative form,
\begin{equation}
 \mathcal L_{\delta,n}H
   =\frac{1}{\mathcal J_{\hat Z}}
     \frac{\partial}{\partial\hat Z^i}
       \left(\mathcal J_{\hat Z}\,
         \delta\dot{\hat Z}^{i}_{n} H\right),
 \qquad
 \hat Z=(\theta,\phi,P_\phi,\mathcal E,\mu).
 \label{eq:ds_transport_operator}
\end{equation}
The Fourier components in this notation include their toroidal
phase factors; repeated phase-space indices $i$ are summed.
The reference magnetic equilibrium and its phase-space measure
are held fixed over the interval considered, as in the
derivation of Eq.~\eqref{eq:3}. The conservative gyrokinetic equation
can then be written
\begin{equation}
 (\partial_t+\mathcal L_0)F
   =-\sum_n\mathcal L_{\delta,n}F+C+S .
 \label{eq:ds_kinetic_operator}
\end{equation}
Since $\mathsf{P}_{O}\mathcal L_0 F=0$ on closed equilibrium
orbits, projection gives the orbit-averaged kinetic equation
underlying Eq.~\eqref{eq:3}, whereas extraction of the $n\ne0$
component gives
\begin{align}
 (\partial_t+\mathcal L_0+\mathcal L_{\delta,0})\delta F_n
 ={}&-\mathcal L_{\delta,n}\overline{F_z}^{(O)}
     -\mathcal L_{\delta,n}\delta\widetilde F_z
     +(C+S)_n \nonumber\\
 &-\sum_{\substack{n'\ne 0,n}}
       \mathcal L_{\delta,n'}\delta F_{n-n'} .
 \label{eq:ds_nonzonal_exact}
\end{align}
The first term on the right-hand side emphasizes the
renormalization of the response: the distribution function
entering the fluctuation drive is not the initial equilibrium,
but the instantaneous orbit-averaged reference distribution, which is
itself modified by the fluctuations. This is the conservative,
distribution-function representation of the renormalized
particle response discussed in Ref.~\cite{zonca_2021}. To reconnect explicitly with the
field equations of that reference, the nonadiabatic response
in its flux-coordinate representation is
\begin{equation}
 \delta g_n=\delta F_n
   -\frac{e}{m}\langle\delta L_g\rangle_n
                 \frac{\partial\overline F_0}{\partial\mathcal E}
   +\frac{RB_\phi}{B_0} \langle \delta A_{\parallel g}\rangle_n
                 \frac{\partial\overline F_0}{\partial\overline\psi},
 \qquad \overline\psi=-\frac{c}{e}P_\phi ,
 \label{eq:ds_nonadiabatic}
\end{equation}
where $\overline F_0$ denotes $\overline{F_0}^{(O)}$ expressed
in the flux coordinates of Ref.~\cite{zonca_2021},
the derivatives are taken at fixed values of the other
invariants, and $ \langle \delta A_{\parallel g}\rangle =J_0(\lambda)\delta A_\parallel$.
The gyroaveraged generalized potential is
\[
 \langle\delta L_g\rangle
 =J_0(\lambda)(\delta\phi-v_\parallel\delta A_\parallel/c)
 +\frac{2m\mu}{e\lambda}J_1(\lambda)\delta B_\parallel ,
\]
with $\lambda=k_\perp v_\perp/\Omega$ and $J_0$, $J_1$ the
Bessel functions. The renormalized response enters
quasineutrality and vorticity through the moments of
$\delta g_n$, and, after projection onto the linear
parallel mode structures, determines the corresponding
kinetic contribution in Eqs.~\eqref{eq:ds_solvability}
and \eqref{eq:ds_gfldr}. The part of the response absorbed
into the reference state is thereby accounted for in the
linear dispersion, with the remaining correction retained
in the projected nonlinear term.

The reduced DSM exploits the weak-field expansion in which
the dominant nonlinear feedback is mediated by the diagonal
interaction of each
symmetry-breaking fluctuation with its conjugate and the
subsequent distortion of the reference plasma state.
In its simplest realization, the non-diagonal coupling term
on the second line of Eq.~\eqref{eq:ds_nonzonal_exact} is
neglected; the nonlinear distortion of the particle response
is retained through $\overline{F_z}^{(O)}$ and, where needed, through
the ZF modification of the orbit propagator.
It is worth noting that the nonlinear coupling term on the second
line of Eq.~\eqref{eq:ds_nonzonal_exact} also contains interaction
sequences that are diagonal in the toroidal mode number.
In particular, emission and subsequent reabsorption of the same
symmetry-breaking fluctuation can generate self-energy contributions
to the renormalized particle propagator, providing a basis for
nonlinear resonance broadening \cite{zonca23}.
A detailed treatment of these processes is beyond the scope
of the present work.
The orbit-dependent zonal response $\delta\widetilde F_z$, meanwhile,
must either be computed from the zonal equations of
Ref.~\cite{Falessi_2023_njp} or shown to be subdominant for
the application under consideration. This is a separate
physical approximation, not a consequence of orbit averaging.
Likewise, retention of explicit zonal-field interactions or
their absorption into the renormalized propagator must be
implemented consistently in the envelope and particle-response
equations, without double counting. Neglect of non-diagonal
interactions is a further reduction compared with the general
envelope formulation; it is not implied by
Eq.~\eqref{eq:ds_ordering} alone.

The causal structure of this reduction can be made explicit
by introducing the propagator $\mathcal U_n(t,t')$ of the
retained linear operator acting on $\delta F_n$ in
Eq.~\eqref{eq:ds_nonzonal_exact}, with
$\mathcal U_n(t',t')=1$. For example, when collisions in
the fluctuating response can be neglected,
\begin{equation}
 \mathcal U_n(t,t')=
 \mathcal T\exp\left[
  -\int_{t'}^t\!ds\,
          (\mathcal L_0+\mathcal L_{\delta,0})(s)
 \right]_{n} ,
 \label{eq:ds_propagator}
\end{equation}
where $\mathcal T$ denotes time ordering and the subscript
$n$ restricts the operator to the corresponding Fourier
component. Writing $\mathcal L=(\mathcal L_0+\mathcal L_{\delta,0})_n$,
we obtain the Dyson series
\begin{displaymath}
\mathcal U_n(t,t')=1-\int_{t'}^t dt_1\,\mathcal L(t_1) +\int_{t'}^t dt_1\int_{t'}^{t_1}dt_2\,
\mathcal L(t_1)\mathcal L(t_2)-\cdots.
\end{displaymath}
In the diagonal approximation, the formal
solution of Eq.~\eqref{eq:ds_nonzonal_exact} is
\begin{align}
 \delta F_n(t)={}&
   \mathcal U_n(t,t_0)\delta F_n(t_0)
   -\int_{t_0}^{t}\!dt'\,
    \mathcal U_n(t,t')\mathcal L_{\delta,n}(t')
       \overline{F_z}^{(O)}(t')\nonumber\\
 &+\int_{t_0}^t\!dt'\,\mathcal U_n(t,t')\,
       \mathcal R_n(t') ,
 \label{eq:ds_retarded_response}
\end{align}
where $\mathcal R_n=-\mathcal L_{\delta,n}
\delta\widetilde F_z+(C+S)_n$ collects the residual retained
terms, with suitable modification if collisional corrections
are included in $\mathcal U_n$.
In particular, this response retains the finite-time
phase relationship with the originating fluctuation.

Substituting Eq.~\eqref{eq:ds_retarded_response} in the
equation for $\overline{F_z}^{(O)}$ gives the following operator
representation of the diagonal Dyson feedback:
\begin{align}
 \partial_t \overline{F_z}^{(O)}(t)
 &=\mathcal R_z(t)+\int_{t_0}^{t}\!dt'\,
         \mathcal K(t,t')\overline{F_z}^{(O)}(t'),
 \label{eq:ds_memory}\\
 \mathcal K(t,t')
 &=\sum_{n\ne0}\mathsf{P}_{O}\,
     \mathcal L_{\delta,-n}(t)
     \mathcal U_n(t,t')\mathcal L_{\delta,n}(t').
 \label{eq:ds_kernel}
\end{align}
Here $\mathcal R_z$ includes
$\mathsf{P}_{O}(C+S)-\mathsf{P}_{O}\mathcal L_{\delta,0}
(\overline{F_z}^{(O)}+\delta\widetilde F_z)$, together with the contributions
from the initial nonzonal response and from $\mathcal R_n$.
Equations~\eqref{eq:ds_memory} and \eqref{eq:ds_kernel} are
schematic operator expressions of the feedback, not explicit
evaluations of the Dyson self-energy or of the transport
coefficients. In particular, they retain the conservative
gyrokinetic operators, the finite orbit width and the
dependence of the kernel on the evolving fields.
For given fields they have the structure of a Volterra
equation, whose iteration generates a Dyson-like series:
the distortion of the reference distribution by a pair of
fluctuations modifies the next particle response, and so on.
When solved self-consistently with the field equations,
the kernel itself evolves with the particle response.
This is the essence of the Dyson resummation discussed in
Ref.~\cite{zonca_2021}, in which successive diagonal
interactions are incorporated in a renormalized equilibrium
instead of being treated as perturbations of a fixed
initial distribution.

In terms of the fluxes of Eq.~\eqref{eq:3}, writing
$I=(P_\phi,\mathcal E,\mu)$ with $a,b$ indexing $P_\phi$ and
$\mathcal E$ at fixed $\mu$, the
symmetry-breaking part of the Jacobian-weighted PSZS flux
at this level of approximation is
\begin{align}
 \mathcal F_{\mathrm{sb}}^{a}(I,t)
 &=\left[\tau_b\sum_{n\ne0}
       \mathsf{P}_{O}\left(\delta\dot I^a_{-n}(t)\delta F_n(t)\right)
      \right]_S\nonumber\\
 &=-\left[\tau_b\sum_{n\ne0}\int_{t_0}^{t}\!dt'\,
      \mathsf{P}_{O}\left(
        \delta\dot I^a_{-n}(t)\mathcal U_n(t,t')
        \mathcal L_{\delta,n}(t')\overline{F_z}^{(O)}(t')
      \right)\right]_S
      +\mathcal F_{\mathrm{res}}^{a}(I,t).
 \label{eq:ds_flux}
\end{align}
The sum over conjugate harmonics is real;
$\mathcal F_{\mathrm{res}}^{a}$ follows from the initial
response and residual terms of Eq.~\eqref{eq:ds_retarded_response}.
The zonal contribution to the flux in Eq.~\eqref{eq:3}, when nonzero,
is added separately. The projection $[\cdot]_S$ acts on
the resulting flux, not on each factor independently;
premature averaging of the particle response would remove
the correlations responsible for transport.

Equation~\eqref{eq:ds_flux} illustrates why, in general,
the flux is a functional of the history of the nonlinear
distribution and the fluctuation spectrum, rather than a
local function of the instantaneous distribution gradients
and fluctuation intensities. The explicit evaluation of
the propagator and the orbit integrals, consistently with
the retained nonlinear modifications of resonance conditions
and radial dispersion, provides a route to describing
resonance broadening, coherent convective redistribution
and nonlocal transport, including ballistic transport events,
without postulating a diffusion process a priori. A bare unperturbed-orbit propagator
does not by itself account for all nonlinear resonance
broadening processes; these require an appropriate
renormalization of the response at the level of reduction
considered.

The DSM thus couples the Schr\"odinger-like equation for
the nonlinear radial envelope, whose coefficients and
parallel structures are consistently evaluated on the ZS,
to the Dyson-like equation for the resonant particle
response which, in turn, determines the evolution of the
ZS and the nonlinear kinetic contribution to the envelope
equation. The equations for the ZFs complete the system.
This is a dynamically coupled reduction of nonlinear
gyrokinetics, not a prescription for the saturation level
of a set of fixed linear eigenmodes.
In particular, weak field amplitudes and
Eq.~\eqref{eq:ds_ordering} are compatible with
nonperturbative resonant interactions: neither a random
phase approximation nor rapid loss of phase coherence
is implied by the separation of parallel-structure and
nonlinear-envelope time scales.

\subsubsection{Reduced models for fluctuation dynamics and phase-space fluxes}
\label{sec:ds_reduced_models}

The above considerations suggest organizing further reductions
according to two distinct, though coupled, aspects of the
dynamics: (i) the evolution of the fluctuation spectrum,
and (ii) the functional dependence of the phase-space fluxes
on the particle distribution and the fluctuations.
Table~\ref{tab:ds_hierarchy} summarizes the physical content
of representative approximations. The DSM occupies a
particular position in this classification: the nonlinear
envelope evolution and the renormalized resonant particle
response are derived from the same dynamical system.
They are not two independent phenomenological closures.

\begin{table}[!t]
\centering
\small
\setlength{\tabcolsep}{4pt}
\renewcommand{\arraystretch}{1.2}
\caption{Two complementary directions of reduction of the
fluctuation-induced PSZS dynamics. Within each group, the
listed descriptions specify different additional assumptions;
the two groups are not to be matched row by row. The
DSM couples the nonlinear envelope description to the
diagonally renormalized particle response.}
\label{tab:ds_hierarchy}
\begin{tabular}{@{}p{0.25\linewidth}p{0.34\linewidth}p{0.34\linewidth}@{}}
\hline
Description & Retained physics & Main additional restriction\\
\hline
\multicolumn{3}{@{}l}{\textit{Fluctuation spectrum}}\\
Nonlinear gyrokinetics & Global nonlinear fields, including zonal fields
 & No reduction beyond the adopted gyrokinetic ordering\\
Nonlinear radial envelopes & Radial dispersion, phases, nonlinear
 structure formation and mode coupling
 & Linear parallel structure on the instantaneous equilibrium\\
Wave kinetics & Propagation and evolution of wave intensities
 & Wave-packet dispersion and phase correlations not fully resolved\\
Mode-energy equations & Feedback on mode energies, individual drive and damping
 & Prescribed spatial mode structure; no coherent phase evolution\\
Prescribed saturation & Given or parametrized fluctuation levels
 & No dynamical evolution equation for the fluctuation spectrum\\
\hline
\multicolumn{3}{@{}l}{\textit{Particle response and fluxes}}\\
Nonlinear gyrokinetics & Full nonlinear particle response
 & No reduction beyond the adopted gyrokinetic ordering\\
Dyson response & History-dependent resonant response and nonlinear
 equilibrium distortion
 & Dominant diagonal feedback; reduced mode coupling\\
Transition matrix & Finite-time, potentially nonlocal displacements
 & Repeated projected transitions require a memory closure\\
Fokker--Planck & Local drift and second-order diffusion, possibly obtained
 from nonlinear trajectories
 & Small jumps on the resolved scale and a local Markov closure\\
Quasilinear & Perturbative resonant fluxes in phase space
 & Statistical phase averaging and, for local fluxes, short memory\\
\hline
\end{tabular}
\end{table}

For example, the finite-time transition matrix defined by
Eq.~\eqref{eq:atep_transition_matrix} in Sec.~\ref{sec:org3771ec2}
can retain nonlocal particle displacements for a
specified time-dependent fluctuation spectrum without
requiring a local diffusion approximation. However, the
iterative application of transition matrices projected onto
constants-of-motion space requires a further hypothesis
concerning the loss of correlations between orbital and
fluctuation phases. In contrast, the Dyson response
retains such correlations over the dynamically relevant
interval through its retarded evolution. Similarly, a local
Fokker--Planck description obtained by truncating the
moment expansion of the transition probabilities need not
be quasilinear, since its drift and diffusion coefficients
may be computed from nonlinear trajectories.

A local quasilinear flux can instead be derived from the
conservative PSZS equation by using the perturbative
particle response along unperturbed orbits, statistically
averaging over wave phases and approximating the
distribution gradients by their values at the current
time when the correlation time is short compared with
the evolution time of the resolved distribution.
The symmetric diffusive part then has the familiar form
\begin{equation}
 \mathcal F_{\mathrm{ql},\mathrm{diff}}^{a}
    =-\tau_b D_{\mathrm{ql}}^{ab}
          \frac{\partial \overline{F_0}^{(O)}}{\partial I^b},
 \label{eq:ds_ql_limit}
\end{equation}
where $D_{\mathrm{ql}}^{ab}$ is the symmetric part of the transport
tensor derived in Appendix~\ref{sec:appendix-quasi-linear-fluxes}.
The full flux in Eq.~\eqref{eq:clean-ql-flux} also includes the
contribution from the antisymmetric part $K_A^{ab}$.
These statistical approximations are not contained in the
definition of the PSZS and should not be
confused with the orbit and spatio-temporal averages used in
Eq.~\eqref{eq:3}. The validity of Eq.~\eqref{eq:ds_ql_limit} requires
small changes of the invariants over a correlation time
and decorrelation sufficiently rapid to suppress coherent
nonlinear trapping on the resolved time scale. It cannot
be established from a small $|\gamma_{Ln}/\omega_n|$ alone.

Within this framework, fully nonlinear global gyrokinetic
simulations provide the reference description for
assessing the physics assumptions of reduced models.
The DSM provides a first-principles-based route to reducing
dimensionality while retaining the nonlinear feedback
responsible for coherent mesoscopic transport. Further
reductions of spectral evolution and particle dynamics
can be adopted where the corresponding orderings or
statistical closures are justified. The numerical workflow
described in Sec.~\ref{sec:org3605332} and illustrated in
Fig.~\ref{figcode_cycle} implements this general approach.
The fluctuation properties are computed on the
evolving nonlinear equilibrium. The chosen description of the
spectrum and particle response determines the phase-space fluxes,
and Eq.~\eqref{eq:3} advances the PSZS in
the presence of sources and collisions. With the zonal
fields evolved consistently, this updates the ZS for
the next stage of the coupled evolution. In particular,
ATEP \cite{Lauber_2024} provides a platform for comparing
different reduced transport closures with PSZS and
flux diagnostics from nonlinear simulations. In this way, the
appropriateness of different levels of reduction can be
assessed on a common physics basis, with the aim of
predicting the cumulative effect of resonant EP
redistribution on burning plasma evolution over the energy
confinement time scale.
To assess the reduced models used in this workflow, it is crucial
to develop PSZS diagnostics for fully nonlinear gyrokinetic simulations,
which represent the highest level of fidelity within the hierarchy.
Accordingly, in Sec.~\ref{sec:org6959246} we derive these diagnostics
and illustrate their implementation in various gyrokinetic and
kinetic-MHD codes. In Sec.~\ref{sec:org3771ec2}, we introduce the
ATEP transport solver.

\section{PSZS diagnostics and cross-code comparison}
\label{sec:org6959246}
In this section, we present numerical methods for reconstructing the PSZS
from nonlinear simulations and discuss their applications. We first derive
a general marker-based diagnostic (Sec.~\ref{sec:org03f4a07}) and illustrate
its implementation in HMGC and ORB5 (Secs.~\ref{sec:hmgc_diagnostic}
and~\ref{sec:orb5-pszs-calculation}). We also discuss the use of the
reconstructed distribution as an evolving control variate and for evaluating
the particle moments entering the equations for the ZFs. We then introduce
EPCoM (Sec.~\ref{sec:EPcom}), which enables distribution mapping between codes
and the analysis of wave-particle resonances. Its capabilities are illustrated
by comparing nonlinear EP redistribution in GTC and XTOR-K simulations
initialized from the same orbit-averaged distribution. The HMGC and GTC results
also provide independent numerical checks of the PSZS governing equation,
Eq.~\eqref{eq:3}.
% In this section, we illustrate how the PSZS framework can be implemented in nonlinear simulation codes and connected to reduced transport modelling.We first introduce a general marker-based diagnostic and discuss its applications to HMGC and ORB5 simulations, including the finite-element representation used in ORB5 (Secs.~\ref{sec:hmgc_diagnostic} and~\ref{sec:orb5-pszs-calculation}). We then present the EPCoM workflow (Sec.~\ref{sec:EPcom}), that has as its core component an implementation of such diagnostic,  which provides common tools for PSZS diagnostics, distribution mapping, and code initialization, illustrated through GTC simulations. Finally, we describe the ATEP transport solver~\cite{Lauber_2024} (Sec.~\ref{sec:org3771ec2}), which evolves PSZS using different reduced transport descriptions and enables their predictions to be tested against nonlinear simulations.
\subsection{Orbit averaging and marker-based PSZS reconstruction}
\label{sec:org03f4a07}
To establish a connection between the PSZS formulation and GK codes that use \(\psi\) as radial coordinate, we first describe how to reconstruct the instantaneous orbit-averaged toroidally symmetric distribution function. Its identification with the PSZS would require the extraction of the macro-/mesoscopic component through an appropriate spatio-temporal filtering procedure, consistently with Ref.~\cite{Falessi_2023_njp}. Here, we reconstruct the full orbit-averaged response, developing the diagnostic independently of the choice of spatio-temporal scales. The appropriate filtering can subsequently be applied to the reconstructed distribution according to the dynamics of interest.
To compute the orbit average, we introduce the following notation: \(\hat{Z} = (\theta,\phi,P_{\phi}, \cal{E}, \mu)\) while \(Z=(\theta, \phi, \psi, \mu, v_{\parallel})\) and, consequently, \(\hat F (\hat{Z}) = F(Z)\). \(J_{\hat {Z}}\) and \(J_{Z}\) are the two Jacobians for the coordinate systems. We now briefly recall that \(\dot{\hat \theta}\equiv 1/J_{\hat Z}\) where
\[
J_{\hat{Z}}
= J\left|\frac{\partial \psi}{\partial P_{\phi}}\right|
\frac{B_{\parallel}^{\ast}}{|v_{\parallel}|},
\]
where \(J=(\nabla\phi\cdot(\nabla\psi\times\nabla\theta))^{-1}\) is the spatial flux-coordinate Jacobian.
This follows directly from the guiding center equation of motion in the reference equilibrium as shown in Ref.~\cite{Falessi_2023_njp}. Recalling the definition of the equilibrium orbit average for the toroidally symmetric part of the distribution function, we get
\begin{equation}
\label{eq:1}
\overline{{\delta F_{z}}}^{( \mathrm{O} )}
=\frac{\oint d\theta\, \hat{\delta F_{z}}/\dot{\hat \theta}}{\oint d\theta/\dot{\hat \theta}}
=\frac{\int d\phi \int d\theta\, J_{\hat{Z}}\, \hat{\delta F_{z}}}{\int d\phi \int d\theta\, J_{\hat{Z}}}.
\end{equation}
We now note that this expression can be written in any phase space coordinate system. As we will see, this is important because it allows the orbit average to be computed directly from marker distributions in whichever phase-space coordinates are most convenient for a PIC implementation as a phase-space volume integral \(\Omega\) characterized by an infinitesimal volume with fixed values for \(P_{\phi}, \mathcal{E}, \mu\):
\begin{equation}
\label{eq:3_recall}
\overline{{\delta F_{z}}}^{( \mathrm{O} )}= \frac{\int_{\Omega} d \hat Z J_{\hat{Z}}  \hat{\delta F_{z}}}{\int_{\Omega} d \hat Z J_{\hat{Z}}} = \frac{\int_{\Omega} d  Z J_{{Z}}  \delta F_{z}}{\int_{\Omega} d Z J_{Z}}
\end{equation}
This shows that the equilibrium orbit average of the toroidally symmetric component of the distribution function can be obtained as the number of particles in \(\Omega\) divided by the phase-space volume of \(\Omega\). It can be viewed as a finite-orbit width generalization of the relation connecting the bounce average with the flux surface average including finite orbit width effects. 

Using Eq.~\eqref{eq:3_recall}, the orbit-averaged toroidally symmetric component of the distribution function can be evaluated directly in any PIC code. In this representation, the perturbed distribution function is discretized as:
\begin{equation}
\label{eq:2}
J_{Z}\delta F(Z,t)\simeq\sum_l\overline{{{\Delta}}}_{l}\delta F(Z_{l})\delta^{(5)}(Z-Z_{l})
\end{equation}
where \(\overline{{{\Delta}}}_{l}\) is readily written as:
\begin{equation}
\label{eq:4}
\overline{{{\Delta}}}_{l} \equiv
\bigl[
( \Delta r \, \Delta\theta \, \Delta\phi \, \Delta \mu \, \Delta v_{\parallel} )
\, J_Z
\bigr]_{l}.
\end{equation}
The numerator of Eq.\eqref{eq:3_recall} then becomes
\begin{align*}
\int_{\Omega} dZ \, J_Z \, \delta F_z
&=
\int_{\Omega} dZ
\sum_l \overline{\Delta}_l \, \delta F(Z_l)\,
\delta^{(5)}(Z - Z_l) \\
&=
\sum_l \overline{\Delta}_l \, \delta F(Z_l)
\int_{\Omega} dZ \, \delta^{(5)}(Z - Z_l) \\
&=
\sum_{l \in \Omega}
\overline{\Delta}_l \, \delta F(Z_l).
\end{align*}
Similarly, the denominator is
\begin{align*}
\int_{\Omega} dZ \, J_Z
&=
\int_{\Omega} dZ
\sum_l \overline{\Delta}_l \,
\delta^{(5)}(Z - Z_l) \\[6pt]
&=
\sum_l \overline{\Delta}_l
\int_{\Omega} dZ \, \delta^{(5)}(Z - Z_l) \\[6pt]
&=
\sum_{l \in \Omega}
\overline{\Delta}_l .
\end{align*}
Combining the two expressions gives the marker-based estimate of the orbit-averaged distribution perturbation,
\begin{equation}
\label{eq:pszs_def_}
\overline{\delta F_z}^{(O)}
=
\frac{
\displaystyle \sum_{l \in \Omega} \overline{\Delta}_l \, \delta F(Z_l)
}{
\displaystyle \sum_{l \in \Omega} \overline{\Delta}_l
}.
\end{equation}
Thus, the orbit-averaged distribution perturbation is obtained as a weighted average over the markers whose phase-space coordinates belong to the infinitesimal domain \(\Omega\), with the weights given by the corresponding marker phase-space volumes. The denominator of Eq.~\eqref{eq:pszs_def_} provides an estimate of the phase-space volume of $\Omega$, from which the bounce/transit time $\tau_b$ is obtained in the infinitesimal-cell limit by dividing by $2\pi\,\Delta P_\phi\,\Delta\mathcal E\,\Delta\mu$. A similar calculation, see e.g. \cite{zonca2015nonlinear, Zestanakis2026}, provides the precession frequency thus characterizing the fundamental frequencies of the quasi-periodic equilibrium motion. These properties will be used in Sec. \ref{sec:EPcom} to develop a diagnostic for wave-particle resonances.

Implementing this diagnostic in nonlinear gyrokinetic codes provides a stringent benchmark of their predictions for energetic-particle transport. This comparison tests whether the codes reproduce the location, sign, magnitude, and time evolution of the redistribution in the phase space. 

\subsection{PSZS reconstruction and transport diagnostics in HMGC}
\label{sec:hmgc_diagnostic}

The Hybrid Magnetohydrodynamic--Gyrokinetic Code (HMGC)~\cite{briguglio1995hybrid,briguglio1998hybrid},
which couples a reduced MHD description of the bulk plasma to a kinetic description
of EPs, has been extensively used to investigate resonant particle dynamics at high
phase-space resolution through Hamiltonian mapping techniques~\cite{briguglio2014hamiltonian}.
This experience makes HMGC a natural candidate for implementing the PSZS diagnostic
introduced in Sec.~\ref{sec:org03f4a07}, which is applied here to investigate EP
redistribution during nonlinear EPM evolution and to verify the corresponding
transport balance.

\begin{figure*}[t]
\centering
\includegraphics[width=0.32\textwidth]{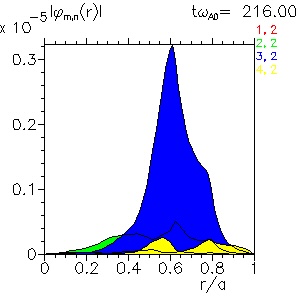}\hfill
\includegraphics[width=0.32\textwidth]{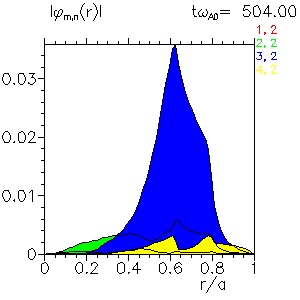}\hfill
\includegraphics[width=0.32\textwidth]{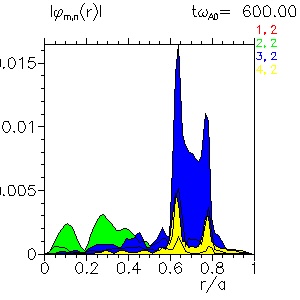}

\medskip

\includegraphics[width=0.32\textwidth]{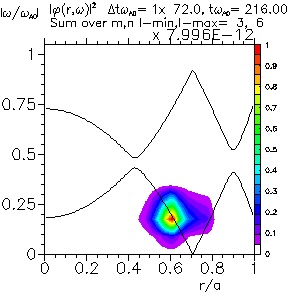}\hfill
\includegraphics[width=0.32\textwidth]{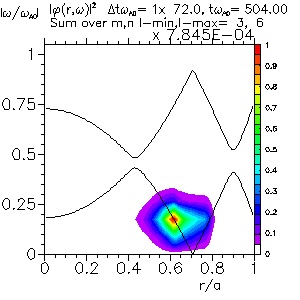}\hfill
\includegraphics[width=0.32\textwidth]{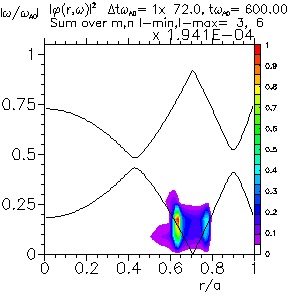}
\caption{Time evolution of the single-$n=2$ mode structure and of the energetic-particle-driven spectral response.
Top row: poloidal field structure at $t=216$, $504$, and $600\,\tau_A$.
Bottom row: energy spectrum in the $(r,\omega)$ plane at the same times.
Saturation starts shortly before $t=500\,\tau_A$ and is essentially complete by $t=600\,\tau_A$.}
\label{fig:sergio_fields_spectra}
\end{figure*}

From Eq.~\eqref{eq:1}, we immediately obtain
\begin{equation}
\overline{\delta N}^{(O)}(I,t)
\equiv
\int d\theta\,d\phi\,J_{\hat Z}\,
\delta F\!\left(Z(\hat Z),t\right)
=
2\pi\tau_b(I)\,\overline{\delta F_z}^{(O)}(I,t),
\label{eq:hmgc_weighted_distribution}
\end{equation}
where $\tau_b$ is the bounce or transit time of the
corresponding equilibrium orbit.
Let $S_{ijk}(I)$ denote the product of the three HMGC deposition
shape functions centered at $(P_{\phi i},\mu_j,\mathcal E_k)$.
The HMGC diagnostic evaluates the quantity $\overline{\delta N}^{(O)}(I,t)$
defined above on the constants-of-motion grid by depositing the weighted marker
contributions using these shape functions, yielding
\begin{equation}
\overline{\delta N}^{(O)}_{ijk}(t)
=
\int dI\,S_{ijk}(I)\,\overline{\delta N}^{(O)}(I,t)
\simeq
\sum_l \overline{\Delta}_l\,\delta F(Z_l,t)\,S_{ijk}(I_l).
\label{eq:deltaFz_ortho}
\end{equation}
To recover an estimate of the normalized orbit average on the
same grid, we divide by the orbit volume evaluated with the
same deposition kernel,
\begin{equation}
\overline{\delta F_z}^{(O)}_{\,ijk}(t)
\simeq
\frac{\overline{\delta N}^{(O)}_{ijk}(t)}
{2\pi\displaystyle\int dI\,S_{ijk}(I)\,\tau_b(I)}.
\label{eq:hmgc_normalized_distribution}
\end{equation}
% Using Eq. (\ref{eq:pszs_def_}), the orbit-averaged distribution function \(\overline{{\delta F_{z}}}^{( \mathrm{O} )}(P_{\phi},\mu, \mathcal{E})\) is deposited on \((P_{\phi i},\mu_j,\mathcal{E}_k) \) using the same particle to grid mapping strategy hard coded in HMGC for marker contributions to grid-based quantities. Accordingly, we introduce the shape functions \(S\), which play the standard role of PIC deposition/interpolation kernels:
% \begin{equation}
% \begin{aligned}
% \delta \overline{F_{z}}^{(\mathrm{O})}(P_{\phi i},\mu_{j},\mathcal{E}_{k})
% &=\int dP_{\phi}\int d\mu\int d\mathcal{E}\,
% S_{P_{\phi}}(P_{\phi}-P_{\phi i})\,S_{\mu}(\mu-\mu_{j})\,S_{\mathcal{E}}(\mathcal{E}-\mathcal{E}_{k})\,
% \delta \overline{F_{z}}^{(\mathrm{O})}(P_{\phi},\mu,\mathcal{E})\\
% &\simeq \sum_{l\in\{i,j,k\}} \overline{\Delta}_{l}\,\delta F_{z}(Z_{l})\,
% S_{P_{\phi}}(P_{\phi i}-P_{\phi l})\,S_{\mu}(\mu_{j}-\mu_{l})\,S_{\mathcal{E}}(\mathcal{E}_{k}-\mathcal{E}_{l})\,.
% \end{aligned}
% \label{eq:deltaFz_ortho}
% \end{equation}
This diagnostic is applied below to a nonlinear EPM case in a simulation with a single toroidal mode number $n=2$. The equilibrium is circular and low aspect ratio, with the mode localized around $r/a \sim 0.6$. In the case discussed here, the dominant resonant structure is associated with the $q \sim 1.5$ surface, while additional poloidal harmonics arise through toroidal coupling. The energetic-particle equilibrium distribution \cite{DiTroia2015Bayesian} is taken as
\begin{equation}
\label{eq:hmgc_ep_dist}
F_{0z} = \frac{1}{(2\pi)^{3/2}}\,\bar{\mathcal{E}}^{\alpha_e-3/2}
\exp\left[-\frac{\left(s^2-s_{\mathrm{res}}^2+u_{\parallel}\Lambda_{\mathrm{res}}\right)^2}{\Delta_s^2}\right]
\exp\left\{-\bar{\mathcal{E}}\left[\left(\frac{\mu B_0/\bar{\mathcal{E}}-\Lambda_{\mathrm{res}}}{\Delta_\Lambda}\right)^2+1\right]\right\} .
\end{equation}
Here \(\bar{\mathcal{E}}=v^2/(2v_{\mathrm{th,h}}^2)\) is the particle energy normalized to the hot-particle thermal energy, \(u_{\parallel}=v_{\parallel}/v_{\mathrm{th,h}}\), \(\Lambda \equiv \mu B_0/\bar{\mathcal{E}}\) is a pitch-angle-like variable and $s$ is the square root of the normalized poloidal flux. The parameter $\alpha_e$ controls the power-law dependence on energy, $\bar{\mathcal{E}}^{\alpha_e-3/2}$, and therefore affects the low-energy behavior and the position of the maximum of the distribution. The first exponential localizes the energetic-particle population around $s_{res}$, while the second selects a narrow region in pitch angle around \(\Lambda_{\mathrm{res}}\) and introduces an overall Maxwellian-like decay with energy. Thus, the chosen equilibrium is concentrated around the phase-space region that is expected to interact most strongly with the mode, making it well suited for discussing nonlinear particle redistribution. The mode structure and the corresponding EPs driven spectra are representend in Fig. \ref{fig:sergio_fields_spectra}. The mode structure is dominated by the resonant $m=3$ harmonic localized near the $q\simeq 1.5$ surface. Due to toroidicity, this component is coupled to the neighboring $m=4$ harmonic with the same toroidal mode number, producing a weaker sideband and in the characteristic multi-peaked radial and poloidal pattern shown in Fig.~\ref{fig:sergio_fields_spectra}.

\begin{figure*}[t]
\centering
\includegraphics[width=0.48\textwidth]{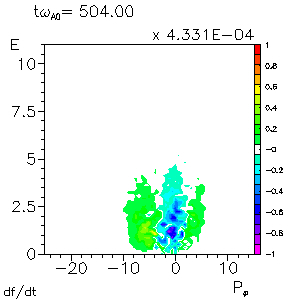}\hfill
\includegraphics[width=0.48\textwidth]{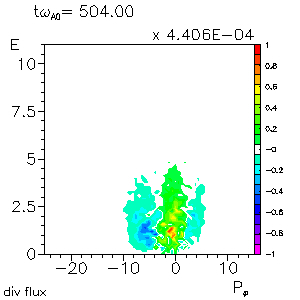}
\caption{Comparison of the time derivative and negative flux divergence
of the unfiltered, collisionless and source-free transport balance underlying Eq.~\eqref{eq:3},
weighted by the local orbit measure $2\pi\tau_b$, in HMGC near the onset of saturation at $t=504\,\tau_A$.
Left: time derivative of the weighted perturbation,
$\partial_t \overline{\delta N}^{(O)}$, with
$\overline{\delta N}^{(O)}=2\pi\tau_b\,\overline{\delta F_z}^{(O)}$.
Right: negative divergence of the Jacobian-weighted
phase-space fluxes. Both quantities are integrated over $\mu$
and shown in the $(P_\phi,E)$ plane.}
% \caption{Comparison of the two sides of the conservative PSZS
% balance in HMGC near the onset of saturation, at
% $t=504\,\tau_A$. Left: time derivative of the Jacobian-weighted
% perturbation $\delta N=2\pi\tau_b\,\overline{\delta F_z}^{(O)}$.
% Right: negative divergence of the phase-space fluxes evaluated
% with the same Jacobian weighting. Both quantities are integrated
% over $\mu$ and shown in the $(P_\phi,E)$ plane.}
% \caption{Verification of the PSZS governing equation close to the onset of saturation at $t=504,\tau_A$. Left: time derivative of the orbit-averaged distribution function in the $(P_\phi,E)$ plane, integrated over $\mu$. Right: corresponding phase-space flux-divergence contribution in the same plane, plotted with the opposite sign according to the convention used for the transport equation. The agreement between the two panels shows that the measured PSZS evolution is consistent with the associated phase-space transport.}
\label{fig:sergio_dfdt_divergence}
\end{figure*}

\begin{figure*}[t]
\centering
\includegraphics[width=0.32\textwidth]{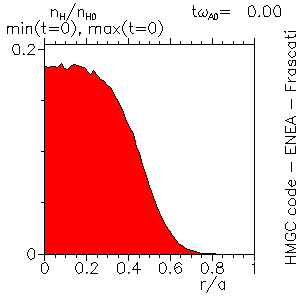}\hfill
\includegraphics[width=0.32\textwidth]{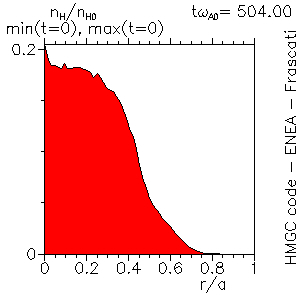}\hfill
\includegraphics[width=0.32\textwidth]{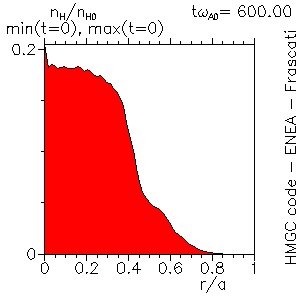}

\medskip

\includegraphics[width=0.32\textwidth]{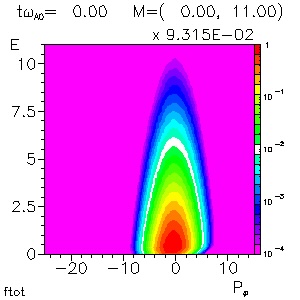}\hfill
\includegraphics[width=0.32\textwidth]{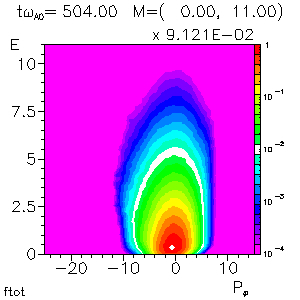}\hfill
\includegraphics[width=0.32\textwidth]{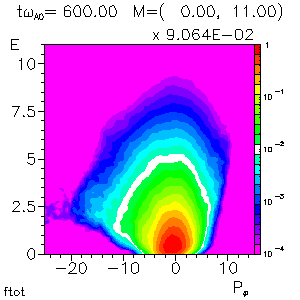}
\caption{Energetic-particle redistribution during the nonlinear
phase of the mode at $t=0$, $504\,\tau_A$, and $600\,\tau_A$.
Top row: energetic-particle density profiles.
Bottom row: Jacobian-weighted orbit-averaged distribution
$N=2\pi\tau_b\,\overline{F_z}^{(O)}$, integrated over $\mu$.}
\label{fig:sergio_density_distribution}
\end{figure*}

Figure~\ref{fig:sergio_dfdt_divergence} compares the time derivative of  $\overline{\delta N}^{(O)}$ with the negative divergence of the Jacobian-weighted phase-space fluxes of Eq.~\eqref{eq:3}. Both quantities are integrated over $\mu$. For the collisionless, source-free case considered here, their agreement provides a numerical check of the conservative orbit-averaged balance underlying Eq.~\eqref{eq:3}, before applying the additional spatio-temporal filter.
% The different terms entering the PSZS governing equation, Eq.~\eqref{eq:3}, can be evaluated using the orbit average defined in Eq. (\ref{eq:deltaFz_ortho}) and are shown in Fig. \ref{fig:sergio_dfdt_divergence}. The figure compares the time derivative of the PSZS with the divergence term appearing in the governing equation. For consistency with the sign convention used in plotting the flux divergence, the right panel shows the negative of the computed divergence, so that the two panels can be compared directly.
For the case considered here, the HMGC simulation shows a clear redistribution of energetic particles, i.e., that shown in Fig.~\ref{fig:sergio_density_distribution}. The redistribution is localized around the phase-space region where the wave-particle power exchange is strongest, and is particularly evident in the canonical toroidal momentum direction, while non-negligible modifications of the distribution function are also observed in energy space.
The contour plots also show that the redistribution is not symmetric. Since with our convention $P_\phi$ increases toward the magnetic axis, particles are transported both inward and outward, but the outward redistribution is stronger. An important feature is the energy dependence of the redistribution. The strongest distortion of the distribution function occurs around the energy where the wave-particle interaction is most effective. This is consistent with the corresponding power-exchange pattern and provides a physical interpretation of the PSZS dynamics as the cumulative effect of resonant transport in phase space.

Between $t=504\,\tau_A$ and $t=600\,\tau_A$, the broadening of the distribution towards smaller $P_\phi$ in Fig.~\ref{fig:sergio_density_distribution} is accompanied by the reorganization of the dominant $m=3$ harmonic into a double-peaked radial structure and the corresponding redistribution of spectral power shown in Fig.~\ref{fig:sergio_fields_spectra}. The comparison between the radial density profiles and the corresponding redistribution in constants-of-motion space illustrates a fundamental aspect of energetic-particle transport. The modification of the radial density profile alone does not uniquely characterize the change in the resonant energetic-particle response. In particular, distributions characterized by similar radial profiles may exhibit substantially different phase-space gradients in the vicinity of wave-particle resonances and, consequently, different stability properties. Retaining this information is essential when computing the cumulative evolution of energetic-particle distributions and fluctuation spectra on the energy confinement time scale.

The main result of this analysis is twofold. First, HMGC reconstructs $\overline{\delta N}^{(O)}$ from the markers using Eq.~\eqref{eq:deltaFz_ortho}, and the PSZS can be recovered using Eq.~\eqref{eq:hmgc_normalized_distribution}. Second, the agreement between $\partial_t\overline{\delta N}^{(O)}$ and the negative divergence of the Jacobian-weighted phase-space fluxes in Fig.~\ref{fig:sergio_dfdt_divergence} provides a numerical check of the orbit-averaged transport balance in a nonlinear EPM simulation.
\subsection{Finite-element representation of PSZS in ORB5}
\label{sec:orb5-pszs-calculation}
Motivated by the results obtained with HMGC, a dedicated PSZS diagnostic was developed for ORB5, a global electromagnetic gyrokinetic PIC code~\cite{JollietCPC2007,BottinoPPCF2011,Lanti2020ORB5}. As discussed by Bottino et al.~\cite{bottino2022pszs}, this diagnostic provides a representation of the orbit-averaged distribution suitable for studying nonlinear wave-particle interactions and coupling gyrokinetic simulations to reduced transport models. In the $\delta F$ formulation adopted in ORB5, the perturbation $\delta F_{\mathrm{ref}}\equiv F-F_{0,\mathrm{ref}}$, where $F_{0,\mathrm{ref}}$ is the reference distribution used in the simulation, is represented by $N$ markers with weights $\delta w_p(t)$. Unlike the HMGC implementation, ORB5 represents the instantaneous orbit-averaged distribution on a tensor-product B-spline basis defined on the three-dimensional actions domain. Thus,
\begin{equation}
\overline{{F_z}}^{(O)}(P_\phi,\mu,\mathcal E,t)=\sum_{l} f_l(t)\,\Lambda_l(P_\phi,\mathcal E,\mu),
\qquad
\Lambda_l=\Lambda_i^d(P_\phi)\Lambda_j^d(\mathcal E)\Lambda_k^d(\mu),
\label{eq:FE_rep_single}
\end{equation}
where $d$ is the spline order and $l\equiv(i,j,k)$. The coefficients \(f_l(t)\) are obtained from a Galerkin projection. Testing with $\Lambda_n$ and integrating over a volume in $\Omega_I$ with a measure $d\Gamma_I$ gives:

\begin{equation}
\sum_l A_{nl}\,f_l(t)=b_n(t),
\label{eq:Galerkin_system_single}
\end{equation}
where
\begin{align}
A_{nl} &= \int_{\Omega_I} d\Gamma_I\,\Lambda_n(P_\phi,\mathcal E,\mu)\,\Lambda_l(P_\phi,\mathcal E,\mu), \\
b_n(t) &= \int_{\Omega_I} d\Gamma_I\,\Lambda_n(P_\phi,\mathcal E,\mu)\,\overline{{F_z}}^{(O)}(P_\phi,\mu,\mathcal E,t).
\end{align}
The same projection can be applied to the orbit-averaged perturbation $\overline{\delta F_{\mathrm{ref},z}}^{(O)}$. The formal PSZS is recovered by applying the additional spatio-temporal filter, $\overline{F_0}^{(O)}=[\overline{F_z}^{(O)}]_S$.
In practice, the measure  $d\Gamma_I$ is chosen consistently with the Monte-Carlo quadrature used to evaluate $b_n(t)$ from the PIC markers. The right-hand side of Eq.~\eqref{eq:Galerkin_system_single} is approximated as
\begin{equation}
b_n(t)\;\approx\;\sum_{p=1}^{N} \mathcal W_p(t)\,\Lambda_n(\hat Z_p(t))
\label{eq:bn_MC_single}
\end{equation}
where \(\hat Z_p(t)=(P_{\phi,p},\mathcal E_p,\mu_p)\) denotes the invariant-space position of marker \(p\), and the sum is taken over the markers belonging to the diagnostic domain.
The effective Monte-Carlo weight \(\mathcal W_p(t)\) depends on the quantity to be reconstructed:
\begin{itemize}
\item \emph{Perturbed orbit-averaged distribution:} if the goal is \(\overline{\delta F_{\mathrm{ref},z}}^{(O)}\), then \(\mathcal W_p(t)=\delta w_p(t)\,\mathcal N_p\), where \(\mathcal N_p\) is the marker normalization implied by the ORB5 loading distribution.
\item \emph{Full orbit-averaged distribution:} if the goal is \(\overline{F_z}^{(O)}\), then \(\mathcal W_p(t)=\left[\delta w_p(t)+F_{0,\mathrm{ref}}(Z_p(t))\right]\mathcal N_p\), where \(Z_p(t)\) denotes the marker phase-space coordinates used to evaluate the reference distribution \(F_{0,\mathrm{ref}}\).
\end{itemize}
For the perturbed distribution, the weight
$\mathcal W_p(t)=\delta w_p(t)\,\mathcal N_p$ plays the role of
$\overline{\Delta}_p\,\delta F_{\mathrm{ref}}(Z_p(t),t)$ in Eq.~\eqref{eq:2},
where $\overline{\Delta}_p$ is the marker phase-space volume defined
in Eq.~\eqref{eq:4}. Thus $b_n(t)$ in Eq.~\eqref{eq:bn_MC_single}
estimates the perturbed particle content weighted by the B-spline
$\Lambda_n$, namely
$\int_{\Omega_I} dI\,\Lambda_n(I)\,\overline{\delta N}^{(O)}(I,t)$,
with $\overline{\delta N}^{(O)}=2\pi\tau_b\,\overline{\delta F_{\mathrm{ref},z}}^{(O)}$
as in Eq.~\eqref{eq:hmgc_weighted_distribution}. The B-spline mass matrix $A_{nl}$ is sparse and symmetric. In the present implementation, the coefficients $b_n(t)$ are computed during the ORB5 run and stored in HDF5 format. The mass matrix is constructed and factorized offline and the system is solved using a Cholesky decomposition. Linear ($d=1$) and quadratic ($d=2$) splines are sufficient for the cases considered here; $d\ge2$ is convenient when derivatives in invariant space are required.

\begin{figure}[htbp]
\centering
\includegraphics[width=0.48\linewidth]{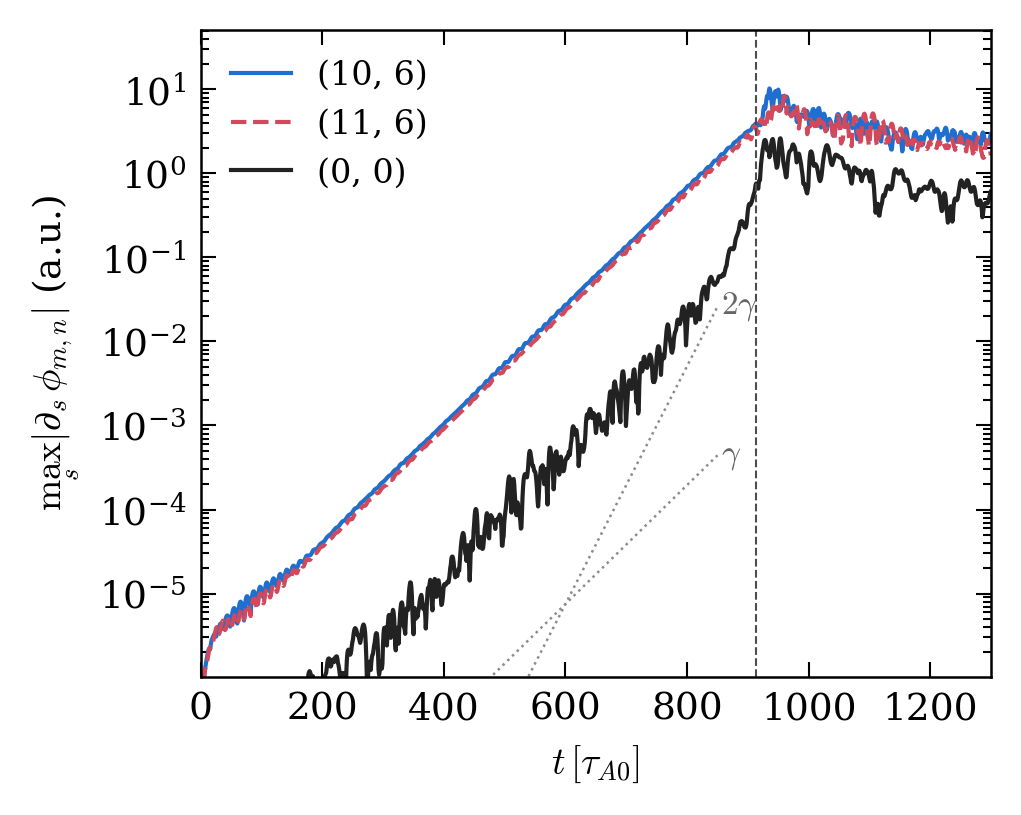}\hfill
\includegraphics[width=0.48\linewidth]{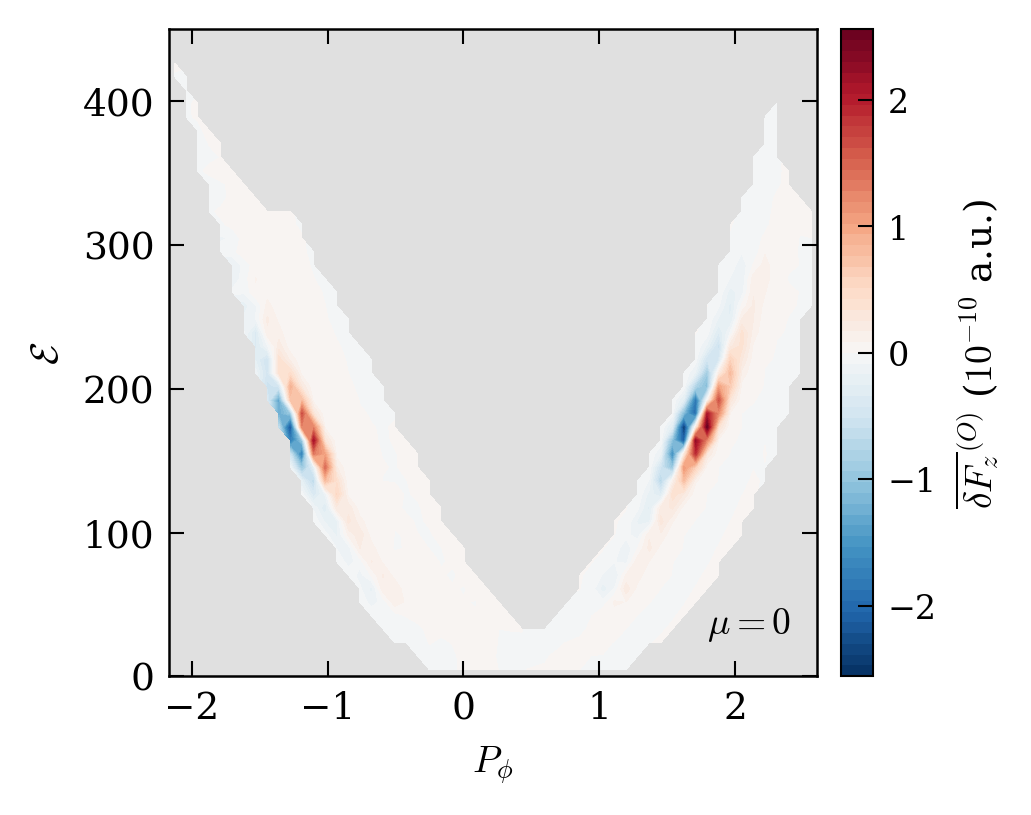}
\caption{ORB5 simulation of the ITPA $n=6$ TAE case, with all species nonlinear and with the $n=0$ field included. Left: time evolution of the maximum over $s$ of $|\partial_s \phi_{m,n}|$ for the two main TAE harmonics $(m,n)=(10,6)$ and $(11,6)$, and for the zonal component $(0,0)$. The vertical dashed line shows the time $t \simeq 913\,\tau_{A0}$ used in the right panel. Right: instantaneous PSZS of the energetic particles, $\overline{\delta F_z}^{(O)}$, at $t \simeq 913\,\tau_{A0}$, in the $(\mathcal{E}, P_\phi)$ plane for the lowest $\mu$ bin, chosen here for illustrative purposes. The two branches are the co- and counter-passing particles.}
% \caption{ORB5 simulation of the ITPA $n=6$ TAE benchmark.
% The left panel shows the time evolution of the toroidal mode amplitudes.
% The right panel shows the reconstructed orbit-averaged energetic-particle
% distribution perturbation $\overline{\delta F_z}^{(O)}$ at
% $t\simeq913\,\tau_{A0}$.}
\label{fig:orb5_tae_saturation}
\end{figure}

This ORB5 diagnostic can reconstruct the PSZS for each kinetic
species in simulations of EP-driven modes, ion-temperature-gradient
(ITG) turbulence, coupled EP-turbulence dynamics, or cases in which
EPs and turbulence interact with MHD activity such as fishbones or
magnetic islands. As an example we show here the ITPA $n=6$ TAE benchmark case. All species (EPs, hydrogen ions and electrons) are nonlinear and the $n=0$ field is included. The mode grows with $\gamma\simeq0.0163\,\omega_{A0}$ and saturates at $t\simeq913\,\tau_{A0}$. Figure~\ref{fig:orb5_tae_saturation} (left) shows the time evolution of the mode. The two
TAE harmonics $(10,6)$ and $(11,6)$ grow exponentially with the growth
rate $\gamma \simeq 0.017\,\omega_{A0}$ and saturate at
$t \simeq 920\,\tau_{A0}$. The zonal component $(0,0)$ grows together
with the TAE. It becomes much stronger shortly before the saturation, and
after the saturation it stays below the TAE amplitude.
Figure~\ref{fig:orb5_tae_saturation} (right) shows the PSZS of the energetic particles at one time, close to the saturation. Here the PSZS is computed as the $\delta F$ content of each B-spline cell in $(P_\phi, \mathcal{E}, \mu)$, divided by the phase-space volume of the same cell. Both quantities are deposited from the markers. The PSZS is localized in a narrow region around $\mathcal{E} \simeq 170$, on both the co- and the counter-passing branch. In this region it has a positive and a negative part next to each other in $P_\phi$. This means that the wave moves the resonant particles in $P_\phi$, i.e. in the radial direction, from one side of the resonance to the other side. Outside this region the PSZS is close to zero.
We use the time window $848$--$919\,\tau_{A0}$, at the end of the linear phase. % Figure~\ref{fig:orb5_power_pszs} shows the EP power $\mathcal P_l$ (a), the change of $b_l$ predicted by Eq.~\eqref{eq:orb5_balance} from (a) only (b), and the change of $b_l$ measured directly from the PSZS diagnostic (c). The predicted and measured maps have the same structure: their correlation coefficient is $r=0.91$. 

One application of this diagnostic is to construct an evolving control variate for $\delta F$ simulations. In an ITG case, for example, the reconstructed instantaneous orbit-averaged thermal-ion distribution can be mapped back to the native ORB5 phase-space coordinates and used as the evolving reference distribution:
\begin{equation}
F_{0}^{\rm CV}(Z,t)
\;\equiv\;
\overline{{F_z}}^{(O)}(P_\phi(Z), \mathcal{E}(Z), \mu(Z),t),
\label{eq:control_variate_def}
\end{equation}
so that the $\delta F$ splitting becomes
\begin{equation}
F=F_{0}^{\rm CV}(t)+\delta F^{\rm CV},
\qquad
\delta F^{\rm CV}\equiv F-F_{0}^{\rm CV}(t).
\label{eq:deltaf_control_variate}
\end{equation}

The choice of the evolving reference distribution is thus motivated
by the physical description of the nonlinear plasma equilibrium
discussed in Sec.~\ref{sec:org44c959f}. In particular, the use of
the orbit-averaged distribution as a control variate naturally
incorporates the macroscopic and mesoscopic modifications of the
distribution function induced by nonlinear transport. The reduction
of statistical noise is a direct consequence of this physically
motivated separation between equilibrium evolution and fluctuations.

The advantage of this approach becomes particularly evident when the distribution function undergoes significant modifications as a consequence of nonlinear transport. In fact, when a time-independent reference distribution is adopted, the marker weights progressively accumulate the contribution associated with the relaxation of the equilibrium profiles, resulting in an increase of their variance and, consequently, of the statistical noise in the evaluation of the moments of the distribution function. By incorporating the evolving PSZS into the control variate, this contribution can be evaluated by numerical quadrature, leaving only the residual distribution $\delta F^{\rm CV}$ to be sampled by the markers. This provides a natural generalization of the adaptive Maxwellian approach of Ref.~\cite{Murugappan2024}, since the evolution of the reference distribution is not constrained by an \emph{a priori} assumption on its functional form. This property is particularly appealing for energetic particles, whose distribution function may develop localized structures in velocity space as a consequence of resonant wave-particle interactions.

\begin{figure}[!b]
\centering
\includegraphics[width=0.82\linewidth]{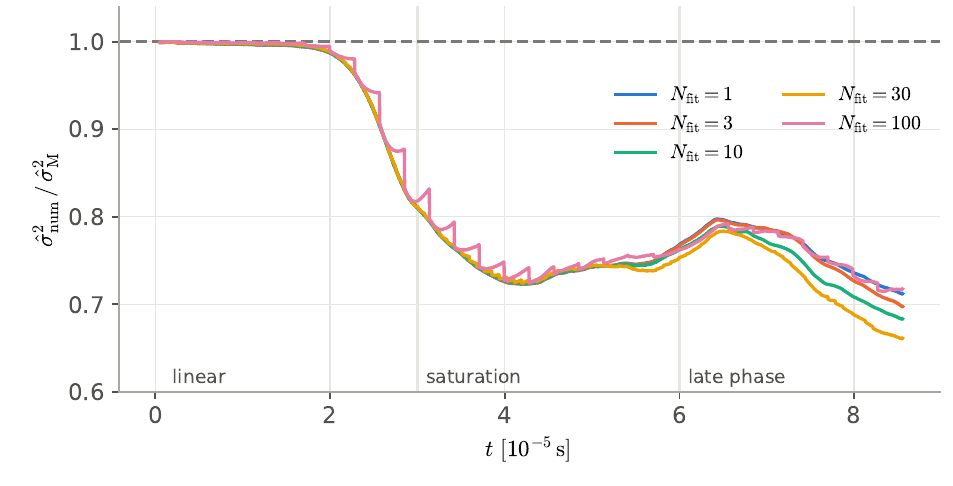}
\caption{Time evolution of the ratio between the variances of the ion reduced weights obtained with the PSZS-based and the static Maxwellian control variates in electrostatic PICLS simulations of ITG turbulence in screw-pinch geometry with adiabatic electrons. Different curves correspond to different numbers of time steps $N_{\rm fit}$ between successive reconstructions of the PSZS. The vertical lines separate the linear, saturation and late phases of the simulation. The reduction of the weight variance during saturation reflects the relaxation of the ion temperature profile. Adapted from Ref.~\cite{BottinoPPCF2026}.}
\label{fig:pszs_control_variate}
\end{figure}

A first demonstration of this approach has been recently presented by Bottino et al.~\cite{BottinoPPCF2026}, who adapted the finite-element PSZS reconstruction developed for ORB5 to the global gyrokinetic PIC code PICLS.

In the implementation proposed in Ref.~\cite{BottinoPPCF2026}, the control variate is expressed as
\[
F_0^{\rm CV}(Z,t)\simeq F_M(Z)+
\Delta F_{\rm fit}^{(O)}(I,t),
\]
where $F_M$ is the initial reference Maxwellian and
$\Delta F_{\rm fit}^{(O)}$ denotes the finite-element
reconstruction of the instantaneous orbit-averaged deviation
from it. As discussed in Sec.~\ref{sec:org03f4a07}, no
additional spatiotemporal filtering is applied here to isolate
the macroscopic and mesoscopic components of the response.
Consequently, $\Delta F_{\rm fit}^{(O)}$ can retain both the
cumulative modifications of the equilibrium distribution induced
by nonlinear transport and contributions evolving on shorter
time scales.

This decomposition is consistent with the equilibrium description introduced in Ref.~\cite{Falessi_2023_njp}, where it was shown that, on macroscopic scales and to leading order in the multipole expansion, the moments of the PSZS determine a generally anisotropic Chew-Goldberger-Low (CGL) equilibrium, of which the Maxwellian equilibrium represents a particular isotropic case. The evolution of $\Delta F_{\rm fit}^{(O)}$ thus allows the description of departures from the initial Maxwellian, including the development of pressure anisotropy and more general non-Maxwellian features associated with resonant wave-particle interactions.

Figure~\ref{fig:pszs_control_variate} shows the results of electrostatic ITG turbulence simulations in screw-pinch geometry with adiabatic electrons. During the linear phase, the distribution function remains close to its initial Maxwellian and the two control variates yield essentially the same weight variance. As the instability saturates and the ion temperature profile relaxes, the PSZS-based control variate reduces the variance of the ion reduced weights by $21\text{--}28\%$ with respect to the static Maxwellian. Interestingly, this reduction is weakly dependent on the frequency at which the PSZS is reconstructed, allowing the additional computational cost to be minimized. These results illustrate how the separation between the evolution of the PSZS and that of the fluctuations can be exploited also from a numerical standpoint. The extension of this approach to strongly non-Maxwellian energetic-particle populations in realistic tokamak geometry remains to be investigated.

A further application of the PSZS reconstruction consists in the
evaluation of the particle moments entering the equations governing
the ZFs.
Once the PSZS is available for all kinetic species, the corresponding moments entering the gyrokinetic quasineutrality equation can be evaluated by mapping the orbit-averaged distribution functions from constants-of-motion space back to the native gyrokinetic coordinates and performing the velocity-space integration by numerical quadrature, following the procedure described in Ref.~\cite{BottinoPPCF2026}. In particular, in the electrostatic and long-wavelength limit, the charge density associated with the PSZS can be written schematically as
\begin{equation}
\rho_z(s,\theta,t)
=
\sum_{sp} q_{sp}
\int d\mu\,dv_{\parallel}\,
J_{sp}\,
\overline{{F_{0,sp}}}^{(O)}
\!\left(P_\phi,\mathcal E,\mu,t\right),
\label{eq:zonal_charge_density}
\end{equation}
where \(sp\) labels the particle species and \(J_{sp}\) is the velocity-space Jacobian.
In the long-wavelength approximation, the contribution of the
PSZS to the zonal electrostatic potential can be estimated from
the simplified quasineutrality equation
\begin{equation}
\nabla_\perp\cdot\left(\epsilon_\perp \nabla_\perp \phi_{z}\right) = -4\pi\,\rho_{z},
\label{eq:zonal_poisson}
\end{equation}
where $\epsilon_\perp$ is the perpendicular polarization coefficient. The associated zonal electric field is given by $\mathbf E_z=-\nabla\phi_z$.
Equations~\eqref{eq:zonal_charge_density} and~\eqref{eq:zonal_poisson}
illustrate the reconstruction of the contribution of the PSZS
to the zonal electrostatic field in the adopted long-wavelength
approximation. As discussed in Sec.~\ref{sec:org44c959f}, the
Zonal State also comprises the residual orbit-averaged particle
response $\delta\overline{F_z}^{(O)}$, which characterizes
neighboring nonlinear equilibria, together with the corresponding
long-lived electromagnetic fields. The self-consistent
determination of these fields requires a consistent treatment of
the particle response and plasma polarization entering the
gyrokinetic quasineutrality equation, given in Eq.~(32) of
Ref.~\cite{Falessi_2023_njp}.
In the electromagnetic case, the PSZS reconstruction can similarly
be used to evaluate the contribution to the parallel current
density entering Ampère's law. The self-consistent determination
of the associated electromagnetic fields, however, requires
specifying the ordering and the corresponding treatment of the
electron dynamics, which is beyond the scope of the present work.

\subsection{PSZS construction using the EPCoM workflow}
\label{sec:EPcom}
In the previous sections, we have illustrated how PSZS can be reconstructed from HMGC and ORB5 simulations with a general phase-space diagnostic, and how this enables evolving control variates and the evaluation of moments entering the ZFs equations. These capabilities provide a common basis for nonlinear cross-validation and coupling to the transport workflow outlined in Sec.~\ref{sec:org3605332}. To support these capabilities across any gyrokinetic and kinetic-MHD code, we introduce the EPCoM~\cite{BrochardEPCoM2026} code. The numerical design and practical applications of EPCoM will be presented in detail in separate papers while here we focus on the overarching methodology.

\begin{figure}[htbp]
\centering
\begin{minipage}[t]{0.5\textwidth}
    \centering
    \includegraphics[height=5cm,keepaspectratio]{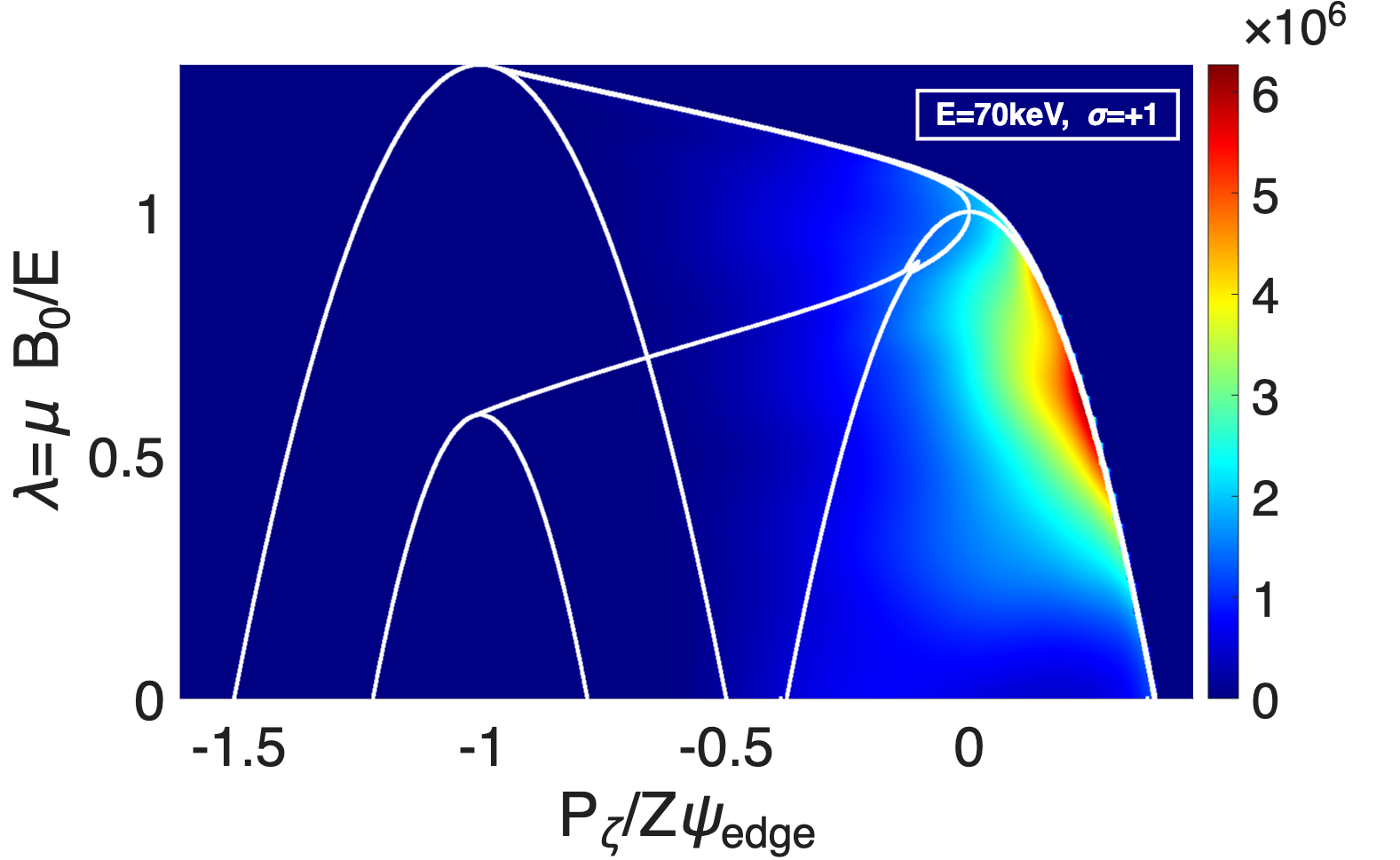}
\end{minipage}\hfill
\begin{minipage}[t]{0.5\textwidth}
    \centering
    \includegraphics[height=5cm,keepaspectratio]{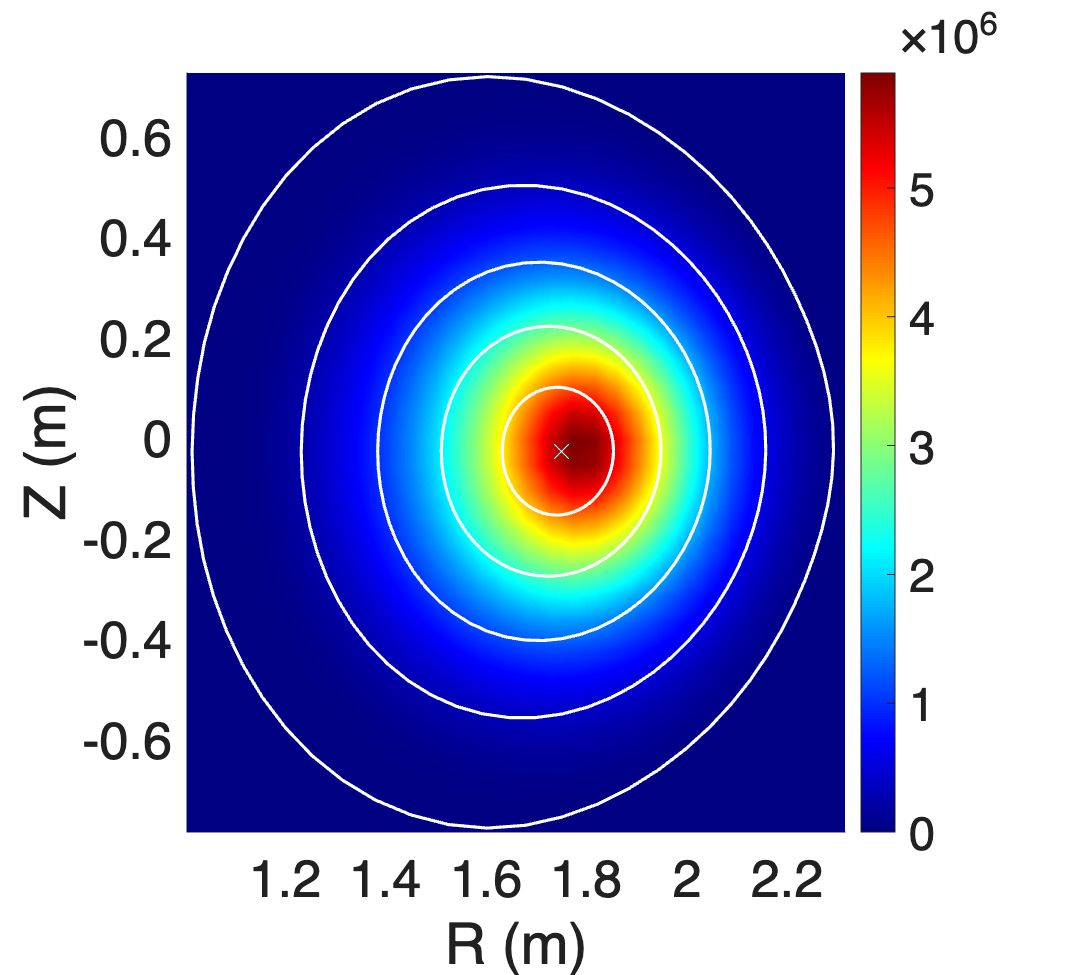}
\end{minipage}
\caption{Mapping of the orbit-averaged distribution for the DIII-D discharge \#178642. Left: $\overline{F_z}^{(O)}$ in CoM space at $E=71 KeV$ and $\sigma \equiv v_{\parallel}/|v_{\parallel}| = +1$; Right: the same distribution expressed using $R,Z$ coordinates at birth energy and pitch values $E_0$ and $p \equiv v_{\parallel}/v$}
\label{fig:distribution mapping}
\end{figure}

Following the approach introduced in Sec. \ref{sec:org03f4a07}, EPCoM computes the instantaneous equilibrium orbit-averaged distribution % \(\overline{F_0}^{(O)}\) and map it to the native phase-space coordinates \(Z_c\) of any % given gyrokinetic or kinetic-MHD code. To perform this mapping, EPCoM takes as 
% % input the MHD equilibrium and a 
from any kinetic description of the particle distribution. The latter can be supplied analytically, e.g., a local Maxwellian or slowing-down distribution, represented numerically by markers or on a grid, e.g., \cite{pankin2004tokamak,HIRVIJOKI20141310}), or reconstructed from experimental measurements (e.g., from the INPA diagnostic \cite{Du_2023}). The input distributions need not be exact equilibrium solutions, since the averaging procedure introduced in Eq.~\eqref{eq:3_recall} and implemented in EPCoM extracts only the component that is stationary under equilibrium motion. EPCoM can then map this component to the phase-space coordinates $Z$\footnote{In the following, we use the physical particle energy $E=m\mathcal{E}$, where $m$ is the particle mass, and the pitch variable $\Lambda=\mu B_0/\mathcal{E}$.}, at either particle or guiding-center positions, and evaluate the corresponding moments. Figure~\ref{fig:distribution mapping} illustrates this mapping for DIII-D discharge \#178642 \cite{Heidbrink_2021}

Using the same methodology employed to construct the orbit 
averaged distribution function, EPCoM can also evaluate the bounce/transit frequency $\omega_b=2\pi/\tau_b$ as described in Sec. \ref{sec:org03f4a07} and, therefore, the phase-space volume element. The analogue of the precession frequency is currently obtained by direct integration of equilibrium particle orbits over $\tau_b$. As shown in Ref.~\cite{Zestanakis2026}, this frequency can also be evaluated without direct time integration of particle trajectories, using a geometric approach similar in spirit to that introduced in Sec.~\ref{sec:org03f4a07}. This capability will be incorporated into future developments of EPCoM. For a given toroidal mode number $n$ and frequency $\omega$, these orbits frequencies enable to calculate the locations  of the wave-particles resonances in the actions space:
\begin{equation}
\omega=n\omega_\varphi-p\omega_b
\qquad p\in\mathbb Z.
\label{eq:epcom_resonance_condition}
\end{equation}
Symmetry-breaking fluctuations can be driven or damped by strong PSZS gradients near these resonances, highlighting the need for an accurate PSZS transport workflow for burning plasma studies as described in the previsous sections. EPCoM represents EP distributions using $\mathcal{C}^2$ splines, allowing the gradient of $\overline{F_z}^{(O)}$ and hence the EP drive to be evaluated accurately. This can help tokamak operations by designing EP distributions that promote or avoid specific AE/EPMs, also depending on their observed impact on microturbulence transport and EP redistribution. 

In the $(P_\varphi,E,\Lambda)$ coordinates, the energetic-particle drive associated with a fluctuation characterized by toroidal mode number $n$ and frequency $\omega$ is evaluated as
\[
\left[n\partial_{P_\varphi}+\omega\left(\partial_E-\frac{\Lambda}{E}\partial_\Lambda\right)\right]\overline{F_z}^{(O)}.
\]

\begin{figure}[H]
\centering
% \begin{minipage}[t]{0.49\textwidth}
% \centering
% \includegraphics[width=\textwidth]{F0_EPCoM.png}
% \end{minipage}\hfill
\begin{minipage}[t]{0.49\textwidth}
\centering
\includegraphics[width=\textwidth]{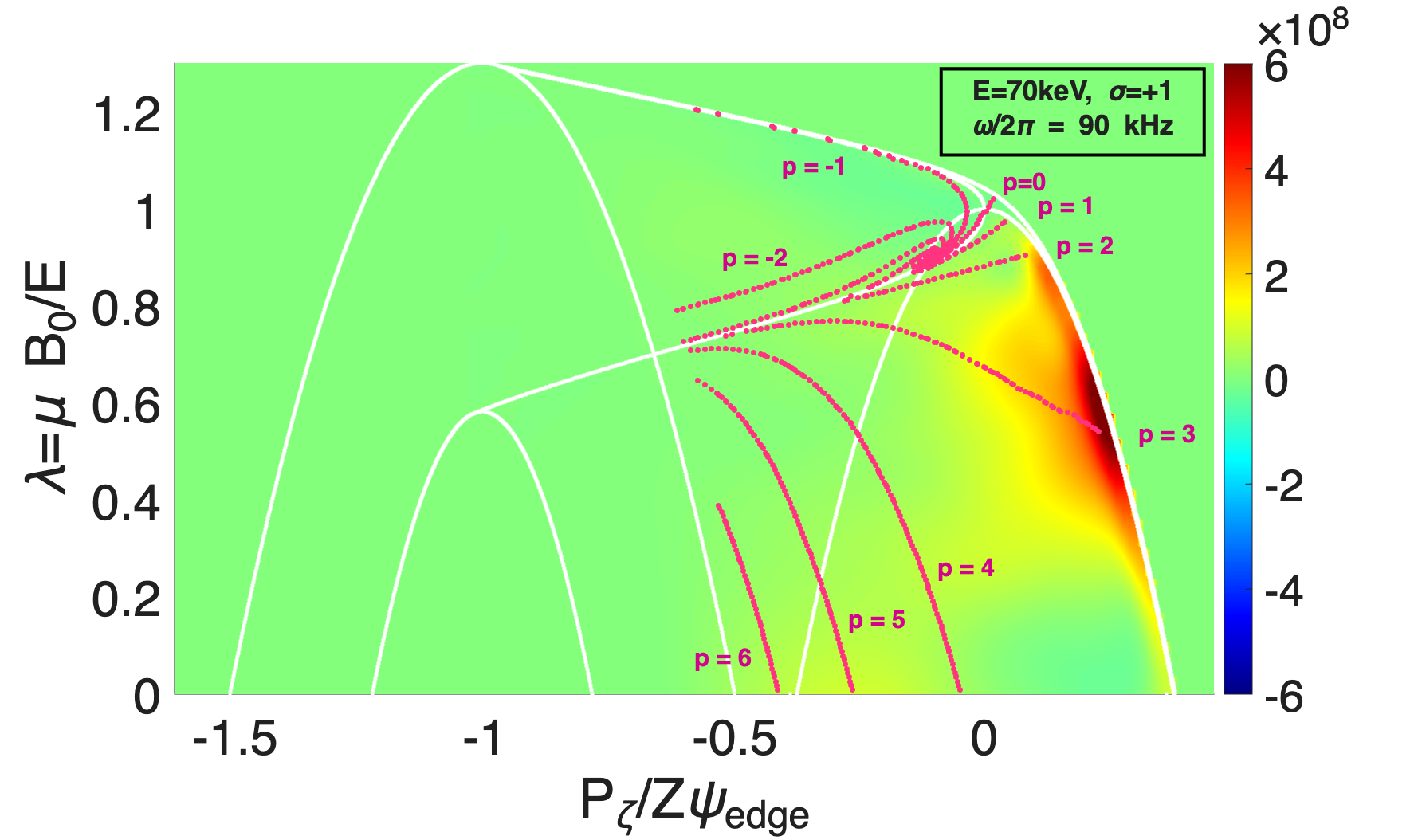}
\end{minipage}\hfill
\begin{minipage}[t]{0.49\textwidth}
\centering
\includegraphics[width=\textwidth]{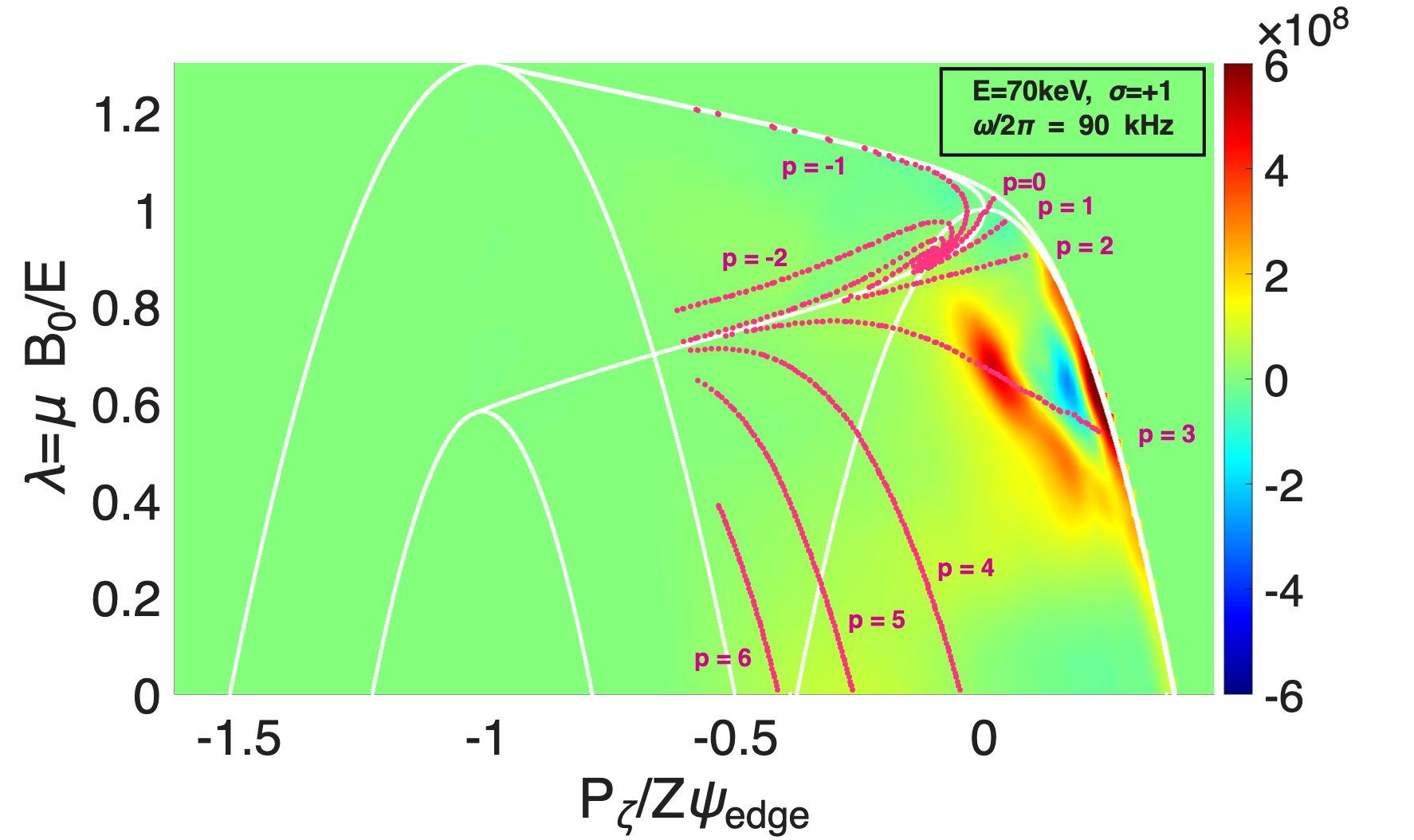}
\end{minipage}
\caption{\label{fig:epcom_drive_map}
Energetic-particle drive
$[n\partial_{P_\varphi}+\omega(\partial_E-(\Lambda/E)\partial_\Lambda)]
\overline{F_z}^{(O)}$
for the $n=3$ beta-induced Alfv\'en eigenmode (BAE) in DIII-D discharge \#178642.
Left: initial distribution.
Right: distribution reconstructed from the GTC simulation at BAE saturation.
Both panels use $E=70\,\mathrm{keV}$, $\sigma=+1$,
$\omega/(2\pi)=90\,\mathrm{kHz}$, and the same color scale.
The pink curves mark the wave-particle resonances
$\omega=n\omega_\varphi-p\omega_b$.}
\end{figure}

An example of the analysis just introduced is displayed in Fig.~\ref{fig:epcom_drive_map} for the DIII-D discharge \#178642.

\begin{figure}[H]
\centering
\begin{minipage}[t]{0.49\textwidth}
\centering
\includegraphics[width=\textwidth]{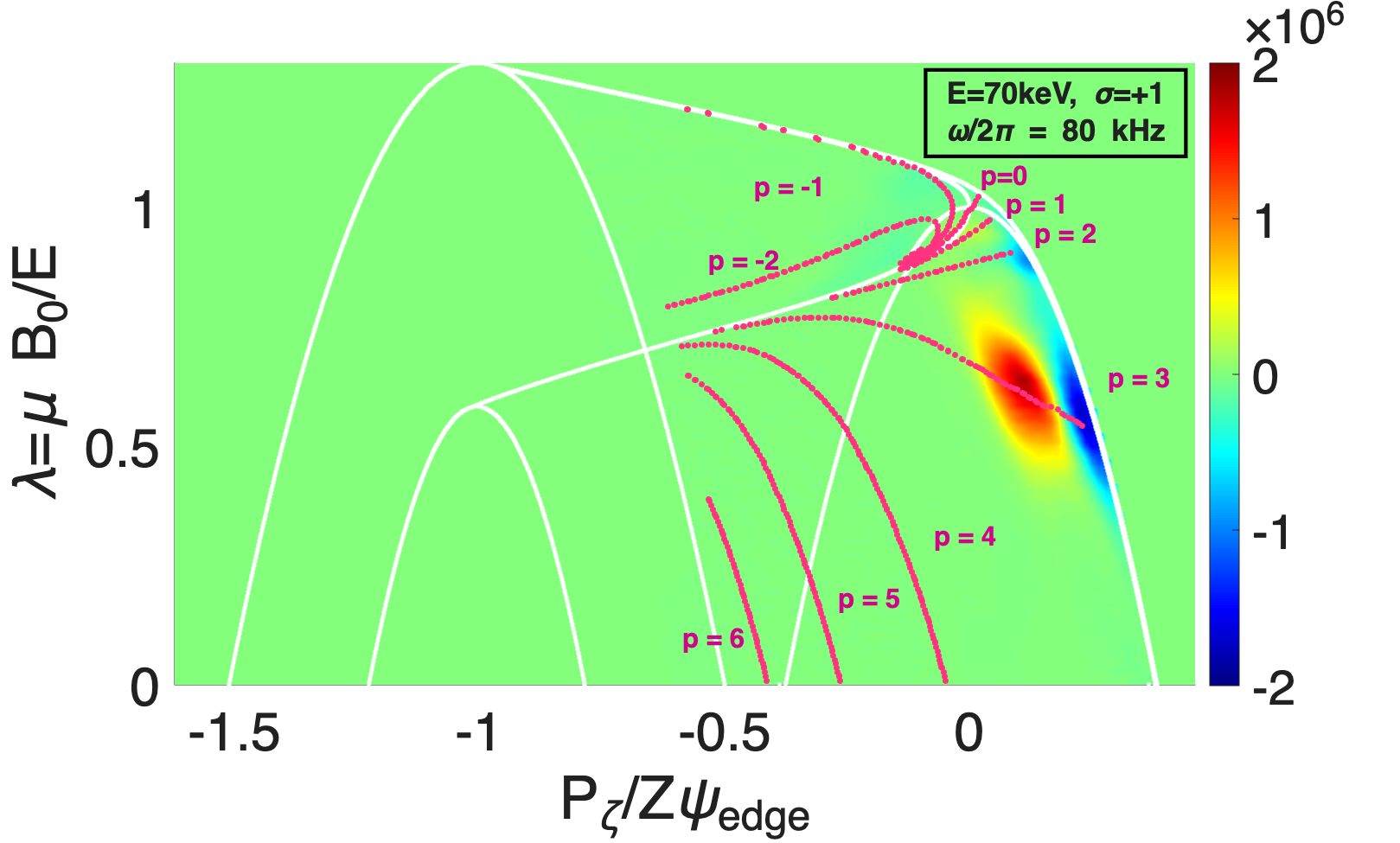}
\end{minipage}\hfill
\begin{minipage}[t]{0.49\textwidth}
\centering
\includegraphics[width=\textwidth]{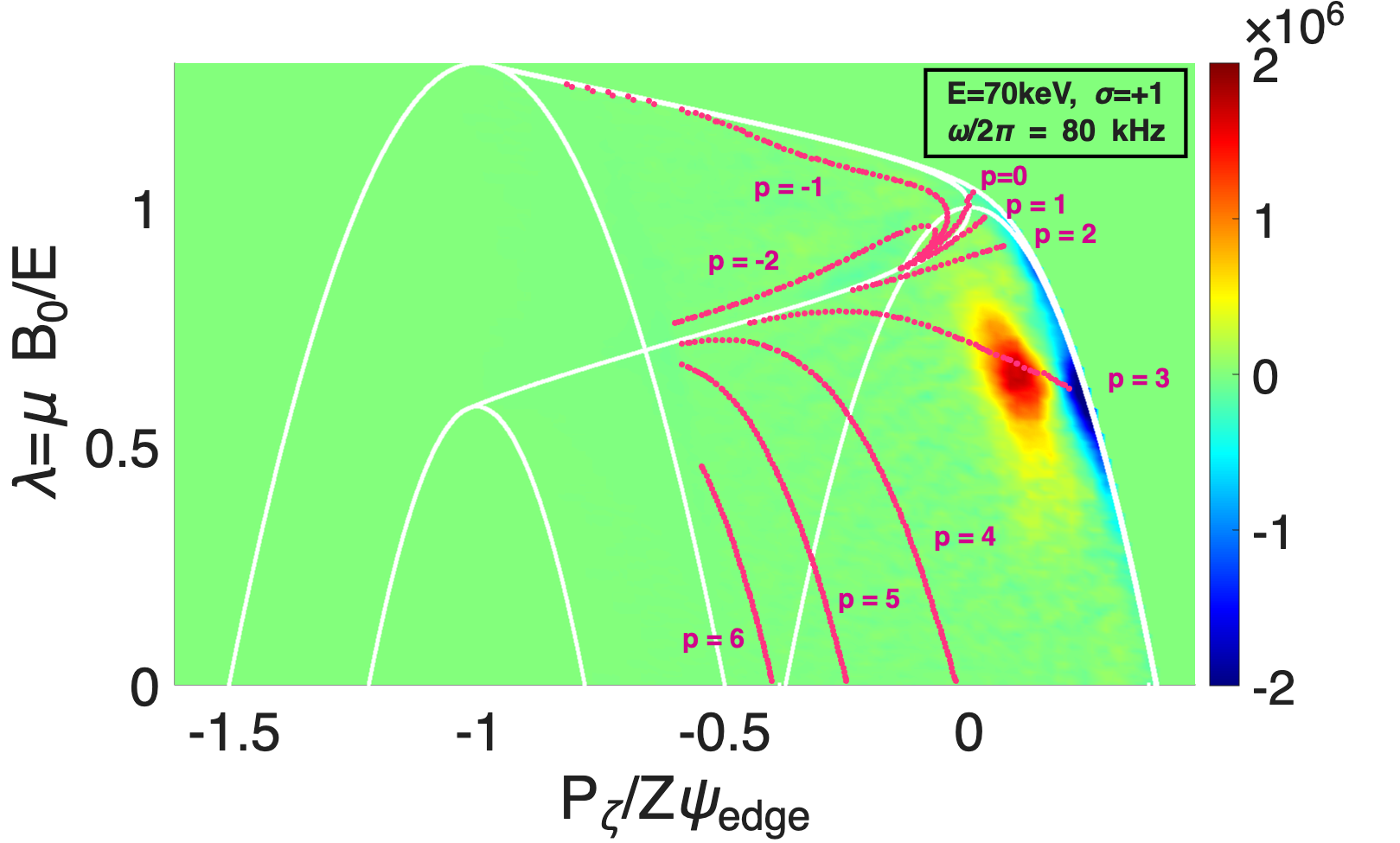}
\end{minipage}
% \caption{\label{fig:epcom_drive_map} EPCoM analysis for GTC DIII-D shot ~\#178642. On all figures, the overlaid pink curves indicate wave-particle resonances \(\omega=n\omega_\phi-p\omega_\theta\) for different values of $p$ with n=3 and $\omega/2\pi$=80-90kHz. First row : Energetic-particle drive $\nabla_{PS}\overline{F_0}^{(O)} = [n\partial_{\varphi} +\omega(\partial_E -\Lambda/E\partial_{\Lambda})]\overline{F_0}^{(O)}$. Second row: The PSZS $\overline{\delta F}^{(O)}$ at BAE saturation.}
% \end{figure}
\caption{\label{fig:epcom_redistribution_map}
Orbit-averaged distribution perturbation
$\overline{\delta F_z}^{(O)}$ at BAE saturation from the GTC
simulation (left) and the XTOR-K simulation (right)
for the $n=3$ BAE in DIII-D discharge \#178642.
The pink curves in each panel mark the wave-particle resonances
$\omega=n\omega_\varphi-p\omega_b$ for different integer harmonics
$p$, with $\omega/(2\pi)=80\,\mathrm{kHz}$.}
\end{figure}

At the time of interest, this discharge features a core-localized $n=3$ BAE with $\omega\sim 85$kHz. According to the left panel of Fig.~\ref{fig:epcom_drive_map}, the BAE is expected to be driven by the $p=3$ resonance near the plasma core at $\Lambda\sim0.6$, the EP drive being strongest there. This expectation is tested by performing GTC simulations on this experimental case with GTC \cite{Wei2026GTC}. The EPCoM equilibrium distribution is directly initialized as a function only of the actions. As GTC uses a  $\delta F$ method, its initialisation consists in describing the gyrokinetic distribution gradients of the markers' weight equation numerically, via equilibrium CoM gradients and the chain rule. This general method can be used in any $\delta F$ code, and is consistent with  control variate scheme introduced with Eq.~\eqref{eq:deltaf_control_variate}, by computing periodically the $\overline{\delta F_z}^{(O)}$ PSZS. An analogue initialization procedure can be introduced for full-F codes by loading markers at particle position following  $\overline{F_z}^{(O)}$. As an example, this is done for the full-F full-orbit XTOR-K code. PSZS diagnostics such as those introduced in Sec.~\ref{sec:org03f4a07} can then be implemented in GTC and XTOR-K, using the CoM grid and jacobian provided by EPCoM.
% Identical PSZS diagnostics are implemented in GTC and XTOR-K, using the CoM grid and jacobian provided by EPCoM. The number of particles per CoM cell, i.e. the numerator of Eq. ~\eqref{eq:pszs_def_}, is obtained with the same method used by HMGC in Eq.~\eqref{eq:deltaFz_ortho}, using third order interpolations kernels for accurate phase space descriptions.
The left and right panels of Fig.~\ref{fig:epcom_redistribution_map} show the PSZS at BAE saturation from GTC and XTOR-K, respectively. They confirm the expected location of the phase space region driving the BAE. The PSZS obtained by both codes are in quantitative agreement both in shapes and amplitude, which provides a nonlinear benchmark for the initialisation of realistic CoM distributions and PSZS diagnostics in both codes.

\begin{figure}[H]
\centering
% \begin{minipage}[t]{0.49\textwidth}
% \centering
% \includegraphics[width=\textwidth]{dot_Pphi_PSZS.png}
% \end{minipage}
% \hfill
% \begin{minipage}[t]{0.49\textwidth}
% \centering
% \includegraphics[width=\textwidth]{dot_E_PSZS.png}
% \end{minipage}
\hfill \begin{minipage}[t]{0.49\textwidth}
\centering
\includegraphics[width=\textwidth]{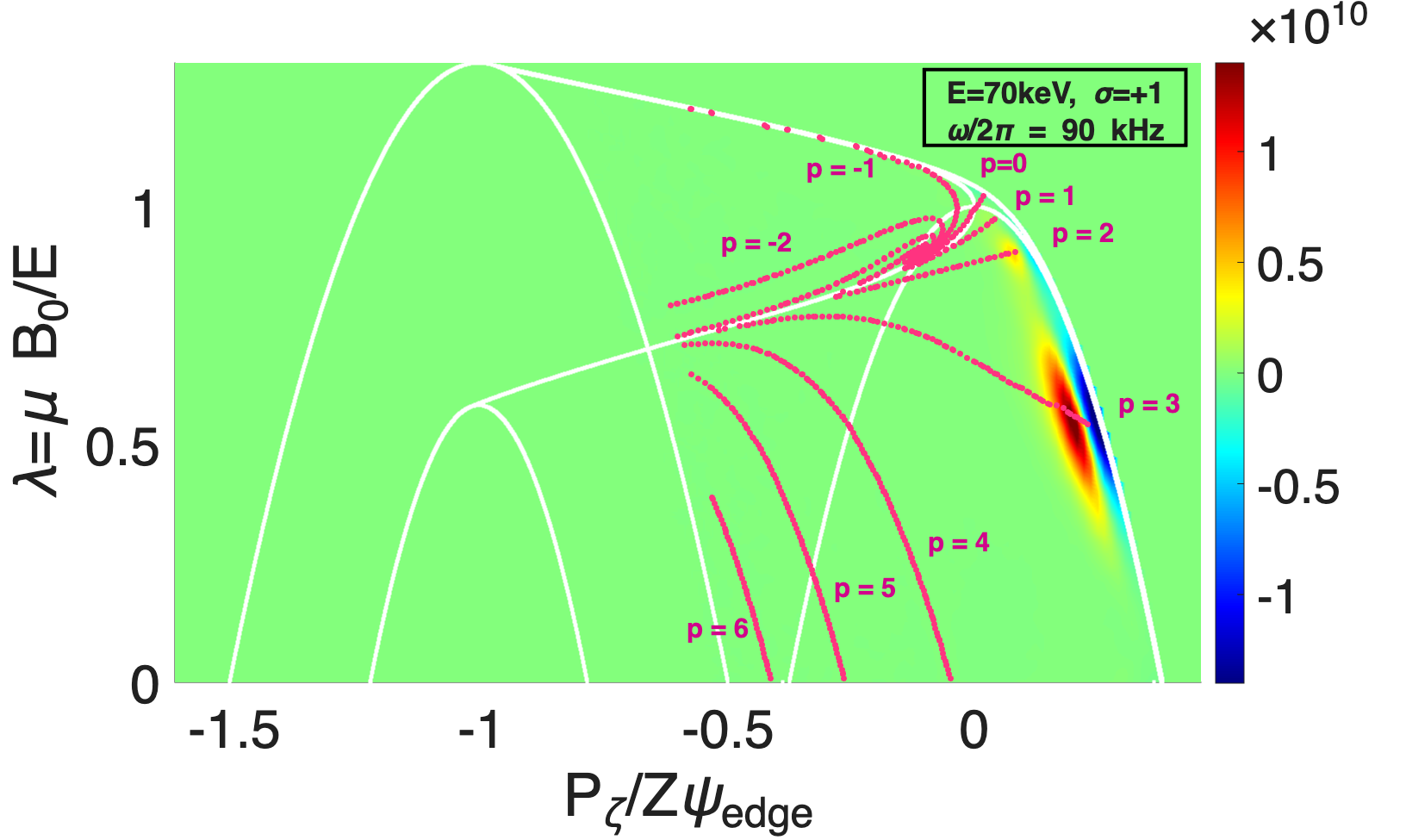}
\end{minipage}
\begin{minipage}[t]{0.49\textwidth}
\centering
\includegraphics[width=\textwidth]{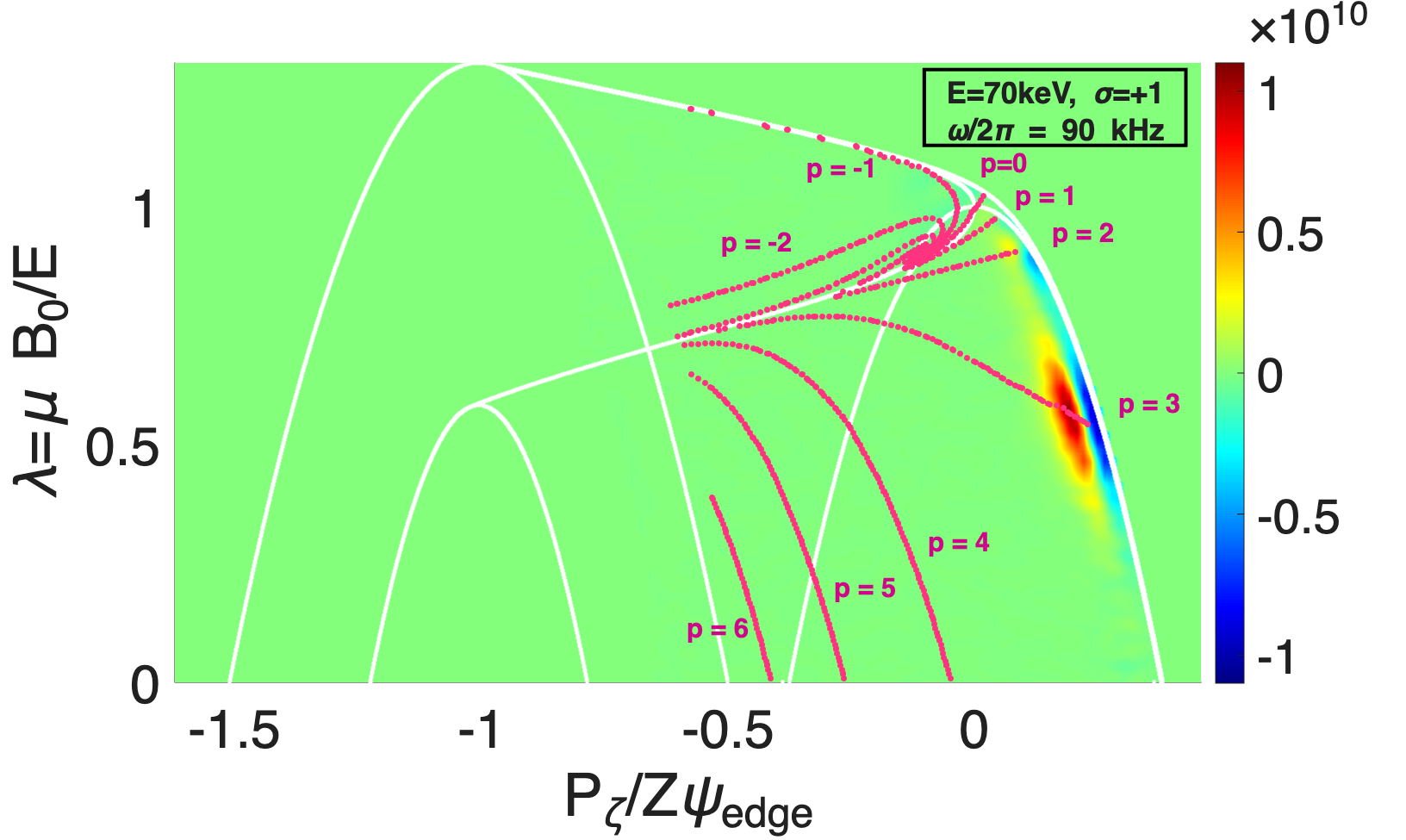}
\end{minipage}
\caption{\label{fig:gtc_flux}
PSZS transport balance from the GTC simulation at BAE saturation
in DIII-D discharge \#178642. The left panel shows the full phase-space divergence
of the PSZS fluxes, including the contribution associated with
$\delta\dot E$, evaluated at $E=70\,\mathrm{keV}$ and displayed
in the $(P_\varphi,\Lambda)$ plane.
The right panel shows the time derivative of the orbit-averaged
distribution perturbation, $\partial_t\overline{\delta F}^{(O)}$.
The agreement between the panels tests the balance in
Eq.~\eqref{eq:3}.}
% \caption{\label{fig:gtc_flux}PSZS flux analysis in GTC simulations, at BAE saturation on DIII-D shot \#178642. Top row : $P_{\varphi}$ and $\mathcal{E}$ PSZS fluxes, consistent with analytical expectations $\dot{\mathcal{E}} = (\omega/n)\dot{P}_{\varphi}$. Bottow row: Divergence of PSZS fluxes and time derivative of $\delta F$ PSZS in quantitative agreement, hence following the PSZS governing equation}
\end{figure}

The feedback between resonant drive and PSZS evolution can be investigated by evaluating the above expression at successive stages of the nonlinear evolution. For fixed $n$ and $\omega$, the difference between the initial and nonlinear drive maps quantifies the modification of the phase-space gradients supplying free energy to the resonance. This comparison provides a physics-motivated synthetic diagnostic of the feedback between resonant drive, nonlinear redistribution and the subsequent modification of the resonant drive. The same methodology can be applied to the HMGC and ORB5 cases discussed above. More generally, the evolution of the ZS can modify the instability drive in the thermal plasma, as illustrated by the stabilization of ITG modes through TAE-induced thermal-ion PSZS~\cite{chen2026ZSITG}.
% This specific work will be discussed in greater length in another paper, including results from the other codes involved in the dedicated ITPA-EP joint activity. 
The EPCoM-based PSZS diagnostic can be used also to evaluate the divergence of the fluxes appearing in Eq. \ref{eq:3} and verify that it matches the PSZS evolution. % Explicit derivation of these fluxes in Boozer coordinates can be found in the appendix. For now these fluxes are not present in XTOR-K diagnostics, as they require explicit separation between equilibrium and perturbed orbit trajectories with the present method. As XTOR-K uses a full-orbit scheme, alternative ways to compute the $\delta\dot{P}_{\varphi},\delta\dot{\mathcal{E}}$ rates of change will be considered in future works. 
Figure~\ref{fig:gtc_flux} compares the divergence of the GTC phase-space fluxes (left) with the PSZS time derivative (right) at BAE saturation. % Since $\nabla_{PS}\overline{F_0}^{(O)} >0$ at the mode location, resonant EPs are expected to be transported outward while giving energy to the mode, which is the case as $\Gamma_{P_{\varphi}}<0$ and $\Gamma_{\mathcal{E}}<0$. Moreover, $\mathcal{E}-(\omega/n)P_{\varphi}$ is expected to be a nonlinear invariant for AEs. This is quantitatively confirmed here as $\Gamma_{\mathcal{E}}/\Gamma_{P_{\varphi}}\sim3.5\times10^4$, while $\omega/n=3\times10^4$.
As in the HMGC analysis of Sec.~\ref{sec:hmgc_diagnostic}, this agreement confirms that the GTC evolution is consistent with the PSZS governing equation, Eq.~\eqref{eq:3}.
% It can be observed that the PSZS dynamics in GTC simulations follows the PSZS governing equation described in Eq.~\eqref{eq:deltaFz_ortho}.
% Indeed, the divergence of the PSZS fluxes is in quantitative agreement with the time derivative of $\delta F$ PSZS. \\

Taken together, these diagnostic and initialization capabilities provide a common interface between nonlinear gyrokinetic or kinetic-MHD simulations and the PSZS transport workflow introduced in Sec.~\ref{sec:org3605332} generalizing the diagnostics introduced for HMGC and ORB5. The diagnosed phase-space fluxes and PSZS evolution provide nonlinear reference results for assessing the reduced transport models implemented in ATEP. On the other hand, EPCoM can map an instantaneous orbit-averaged distribution, obtained either from a nonlinear simulation or from an ATEP transport step, and transfer it to the native phase-space coordinates of a selected code and use it to initialize a subsequent nonlinear calculation. Nonlinear and reduced transport predictions can therefore be compared starting from the same orbit-averaged distribution. These capabilities provide the basis for the exchange of distributions and diagnostics as outlined in Fig. \ref{figcode_cycle}, linking transport-time-scale evolution to nonlinear verification.

\section{PSZS transport solver: ATEP}
\label{sec:org3771ec2}
Building on the ZS framework~\cite{falessi2019,Falessi_2023_njp} introduced in Sec.~\ref{sec:org3605332}, the ATEP transport solver~\cite{Lauber_2024} provides the infrastructure required to evolve PSZS on transport time scales within the workflow illustrated in Fig.~\ref{figcode_cycle}. ATEP advances the orbit-averaged distribution using different transport descriptions, including transition-matrix, Fokker-Planck, and phenomenological models \cite{Sterkl2025}. These descriptions can be applied to the same initial PSZS, allowing their predictions to be compared consistently. The diagnostics presented in the preceding sections, together with the distribution-mapping capabilities of EPCoM described in Sec.~\ref{sec:EPcom}, provide the basis for testing these predictions against nonlinear simulations initialized from the same $\overline{F_z}^{(O)}$.

\begin{figure*}[t] \centering \includegraphics[width=0.99\textwidth]{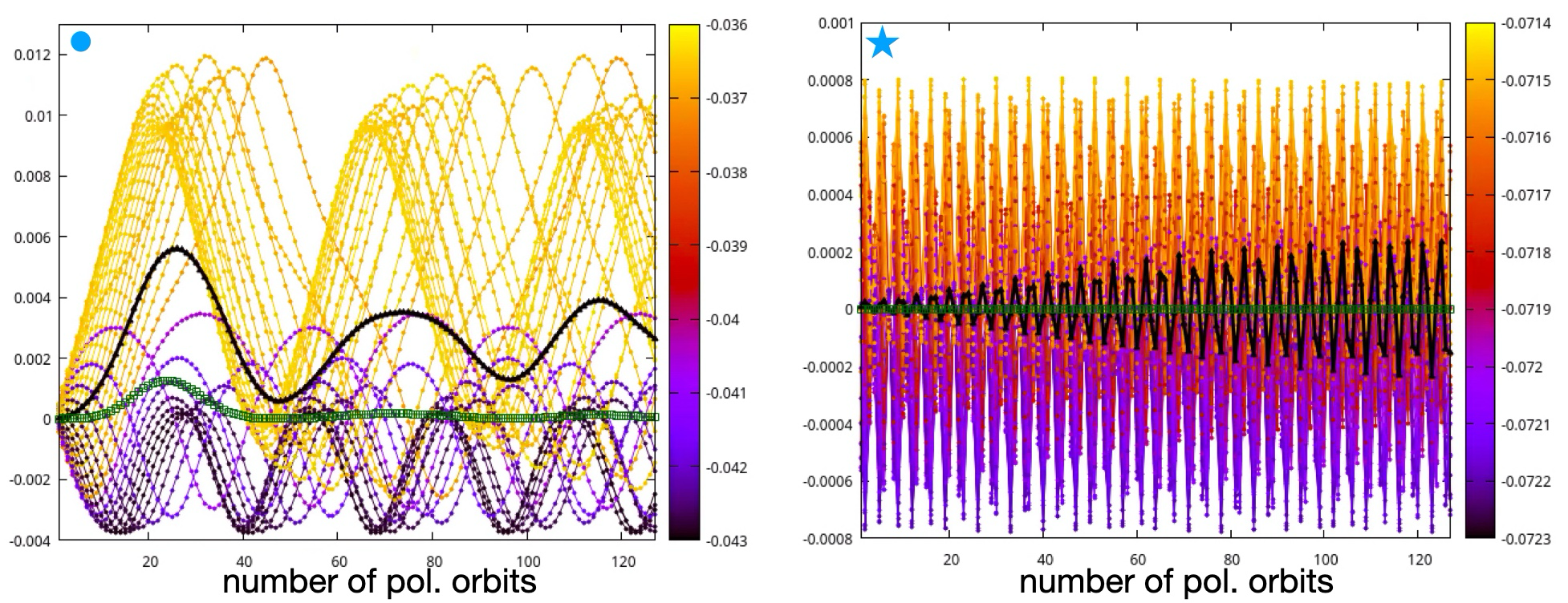}
\caption{Sampling of trajectories used to construct the finite-time transition probabilities in ATEP, illustrated by the orbit-averaged change in canonical toroidal momentum, $\Delta P_\phi$, for resonant (left) and non-resonant (right) orbits. In each panel, the colored curves show markers launched from the source cell $C_j$. Time is measured in poloidal transits, and the colors encode the final $P_\phi$ (labeled $P_z$ in the figure) after 128 transits. The blue circle and star identify the resonant and non-resonant launch points, respectively, in Fig.~\ref{fig:atep_drift_map}. The black curve shows the displacement averaged over the markers. The green curve divides this average by the number of completed poloidal orbits, giving a mean displacement per orbit proportional to $\langle dP_\phi/dt\rangle$.  The green curve is multiplied by 10 in the left panel. The non-resonant mean stays close to zero, whereas the resonant ensemble develops a net displacement over the tracking interval. 
\label{fig:phase_average_resonance_scan} }
\end{figure*}

As discussed in connection with Table~\ref{tab:ds_hierarchy} in the hierarchical description of PSZS transport, ATEP can be formulated naturally in terms of finite-time transport processes in phase space. In fact, marker trajectories obtained by integrating the gyrokinetic equations with an assigned, time-dependent, fluctuation spectrum over a prescribed time interval define transition probabilities between phase space slices. This transition-matrix retains the finite displacement information generated by the orbit dynamics and constitutes the most general transport description presently implemented within the code. Reduced local transport equations, including the Fokker-Planck description discussed below, can then be obtained from this representation under additional assumptions.
To construct the fluctuation-induced transport operator, similarly to Sec. \ref{sec:hmgc_diagnostic}, the guiding center phase-space is partitioned into cells $C_j$ around representative actions $\mathbf I_j=(P_{\phi,j},E_j,\mu_j)$. Each cell is populated at the initial time with markers. These are advanced with HAGIS~\cite{Pinches1998} over a common interval $\Delta t$. This procedure defines transition probabilities between cells, corresponding to an Ulam discretization of the underlying Perron-Frobenius operator~\cite{Ulam1960,Froyland2001}. At the level of the underlying continuous transfer operator, this description is exactly equivalent to the direct evolution of the distribution function, since the transition probabilities account for the full time history of the fields over the prescribed interval. In the present reduced description, consistently with previous sections, the phase-space transition map is projected onto the action space $\mathbf I=(P_\phi,E,\mu)$ where $E=m\mathcal E$ is the physical particle energy.  Denoting by $C_j$ the $j$-th cell of this domain, the finite-time transition matrix is defined as
\begin{equation}
\label{eq:atep_transition_matrix} T_{ij}(\Delta t) = P\left( \mathbf I(t+\Delta t)\in C_i \,\middle|\, \mathbf I(t)\in C_j \right).
\end{equation} The transition probabilities are estimated from the ensemble of guiding-center trajectories initialized in each source cell, including the appropriate sampling of the orbital phases. Figure~\ref{fig:phase_average_resonance_scan} shows these trajectories for a resonant and a non-resonant ensemble, together with the mean $P_\phi$ displacement of each ensemble.
The transition matrix advances cell populations, $N_i(t+\Delta t)=\sum_jT_{ij}N_j(t)$.  Writing $N_j=V_jf_j$, where $V_j=\int_{C_j}d\Gamma_I$ and $f_j$ is the PSZS, the equivalent distribution update is $f_i(t+\Delta t)=V_i^{-1}\sum_jT_{ij}V_jf_j(t)$. This formulation provides a direct connection between the finite-time guiding-center dynamics and the evolution of the orbit-averaged distribution function.  It does not require the displacement distribution to be Gaussian or local in constants-of-motion space, and can therefore retain finite jumps and nonlocal transport between separated cells.  The resulting Markov approximation arises from the repeated coarse-graining of the dynamics into finite cells in action space. At each transport step, only the cell populations are retained, leading to a loss of information about the distribution of particles within each cell and about correlations between particle orbital phases and fluctuation phases. The applicability of this approximation must therefore be assessed with respect to both the resolution in action space and the characteristic time scales of phase decorrelation, nonlinear trapping and coherent radial propagation. This distinction is particularly relevant when comparing the transition-matrix approach with the Dyson-Schr\"odinger description of coherent mesoscopic transport processes, see, e.g., Table~\ref{tab:ds_hierarchy}. A related finite-time description underlies the kick model of Podest\`a et al.~\cite{Podesta2014}. For each initial bin in $(P_\phi,E,\mu)$, that model uses ORBIT trajectories to tabulate the joint distribution of $(\Delta P_\phi,\Delta E)$ and samples the resulting kicks to advance individual NUBEAM markers.

When the terms involving the third and higher conditional moments of the phase-space displacements are negligible, the transition-matrix evolution can be approximated by a Fokker–Planck equation with drift and diffusion coefficients obtained from the first and second conditional moments, respectively. Under these assumptions, the nonlocal transition-matrix evolution is described with a Fokker-Planck approximation. For a marker $p$ initialized in $C_j$, define the finite-time displacements
\begin{equation} \Delta P_{\phi \,p} = P_{\phi \,p}(t+\Delta t)-P_{\phi \,p}(t), \qquad \Delta E_p = E_p(t+\Delta t)-E_p(t),
\end{equation} and the conditional ensemble average
\begin{equation} \langle Q\rangle_j = \frac{ \sum_{p:\,\mathbf I_p(t)\in C_j}w_p Q_p }{ \sum_{p:\,\mathbf I_p(t)\in C_j}w_p },
\end{equation} where $w_p$ are nonnegative sampling weights.
The finite-time estimates of the drift coefficients entering the Fokker-Planck equation are
\begin{equation}
\begin{aligned} \left\langle \frac{dP_\phi}{dt} \right\rangle &\simeq \frac{\langle\Delta P_\phi\rangle_j}{\Delta t}, \\ \left\langle \frac{dE}{dt} \right\rangle &\simeq \frac{\langle\Delta E\rangle_j}{\Delta t},
\end{aligned}
\end{equation} while the corresponding diffusion coefficients are
\begin{equation}
\label{eq:atep_marker_moments}
\begin{aligned} D_{P_\phi P_\phi} &\simeq \frac{\langle(\Delta P_\phi)^2\rangle_j}{2\Delta t}, \\ D_{EE} &\simeq \frac{\langle(\Delta E)^2\rangle_j}{2\Delta t}, \\
D_{P_\phi E}=D_{E P_\phi}
&\simeq
\frac{\langle\Delta P_\phi\,\Delta E\rangle_j}{2\Delta t}.
\end{aligned}
\end{equation}
These finite-time moments provide the drift and diffusion coefficients entering the Fokker-Planck equation. The mixed diffusion coefficient $D_{P_\phi E}$ accounts for correlated fluctuation-induced displacements in canonical toroidal momentum and energy. Figure~\ref{fig:atep_drift_map} compares the resonance structure (left) with the fluctuation-induced drift $v_{P_\phi}\equiv\langle dP_\phi/dt\rangle$ (right) in the $(P_\phi,\Lambda)$ plane at fixed energy for a single toroidal Alfv\'en eigenmode. The blue circle and star in the top row mark the initial conditions for the two trajectory ensembles in Fig.~\ref{fig:phase_average_resonance_scan}. Therefore, the evolution of the orbit-averaged PSZS, including collisional and source contributions, is represented by the following Fokker-Planck equation:

\begin{figure*}[!t] \centering \includegraphics[width=0.99\textwidth]{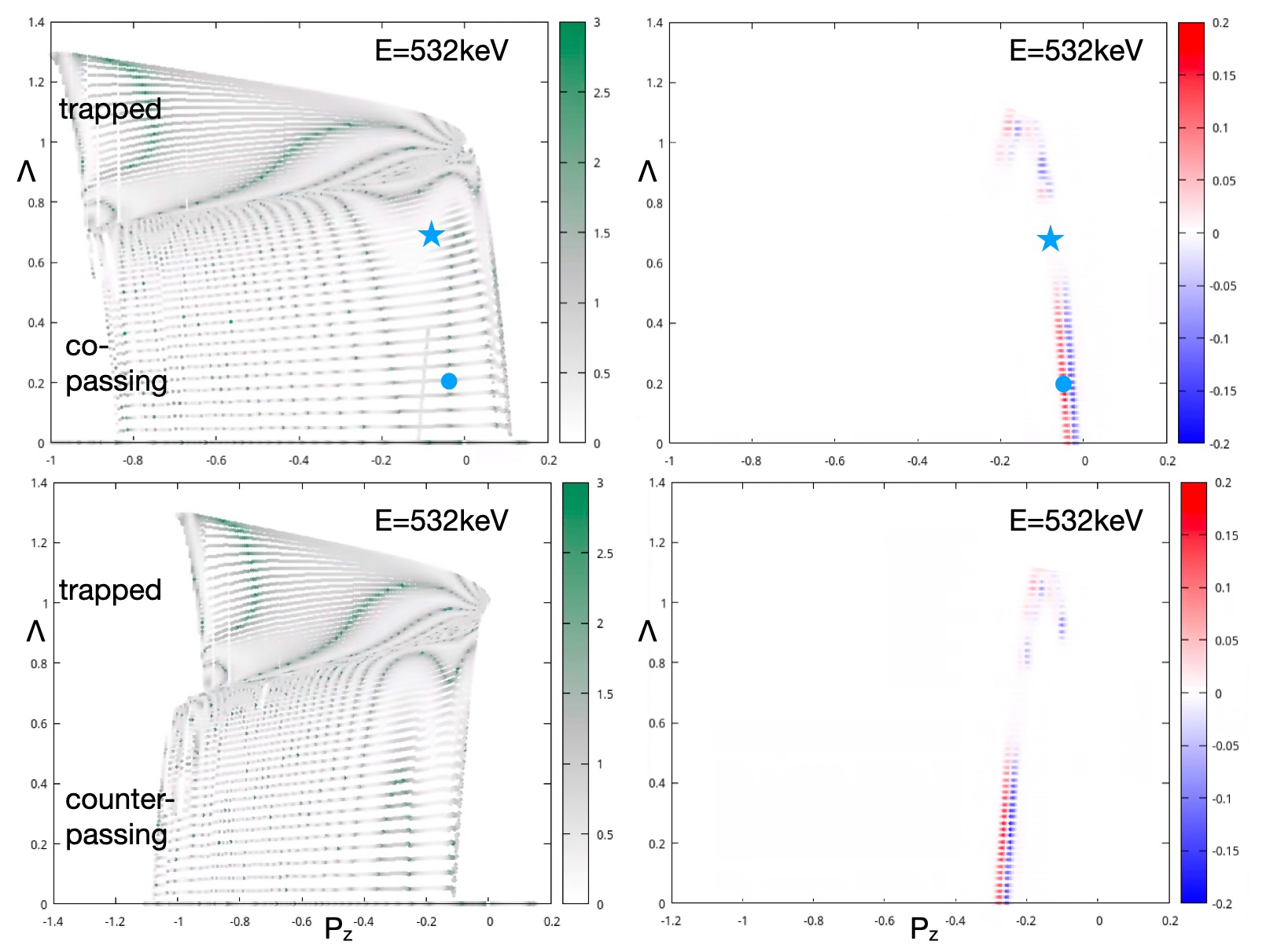}
\caption{Left: CoM-space resonances (green) for an $n=18$ TAE mode with $532\,\mathrm{keV}$ NBI hydrogen particles in the ITER \#101006 pre-fusion scenario. Consistently with Sec.~\ref{sec:EPcom}, the resonance strength is given by $\log\!\left(\left|1/\omega_{\mathrm{TAE}} - n\omega_{\zeta} - m\omega_{\theta}\right|\right)$ for different poloidal harmonics $m$. On the top, co-passing and trapped phase-space regions are shown; on the bottom, counter-passing and trapped regions. Right: corresponding $\langle dP_z/dt\rangle$. In both top panels, the blue circle marks the launch point of the resonant ensemble shown on the left in Fig. \ref{fig:phase_average_resonance_scan}, and the blue star marks the launch point of the non-resonant ensemble shown on the right % The overall structure is an inverted parabola in the $P_z$--$\Lambda$ plane, corresponding to the mode's radial location. Whenever overlap occurs, the associated transport becomes significant. 
% $(\delta B/B = 10^{-4})$.
    % Phase-space dependence of the fluctuation-induced drift coefficient $v_{P_\phi}\equiv\langle dP_\phi/dt\rangle$, expressed in arbitrary units, for a single toroidal Alfv\'en eigenmode with $n=13$ and $\delta B/B=5\times10^{-6}$.  The drift coefficient is represented as a function of the radial coordinate $s$, defined as the square root of the normalized poloidal flux (panels a,b), and of the canonical toroidal momentum $P_\phi$ (panels c,d).  Different phase-space slices are considered: panels (a,c) show the dependence on the pitch-angle parameter $\Lambda$ at fixed particle energy $E=m_i\mathcal{E}=800\,\mathrm{keV}$, where $m_i$ is the ion mass; panels (b,d) show the dependence on the energy coordinate $E_S$ at fixed $\Lambda=\mu B_0/\mathcal{E}=0.2$.  The comparison illustrates the representation of the fluctuation-induced drift in real-space and constants-of-motion coordinates.
}
\label{fig:atep_drift_map}
\end{figure*}
\begin{equation}
\label{eq:6}
\begin{aligned} \partial_t \overline{{F_0}}^{(\mathrm{O})} =& \frac{1}{\tau_b} \Bigg( -\frac{\partial}{\partial P_\phi} \left(\tau_b \left\langle \frac{dP_\phi}{dt} \right\rangle \overline{{F_0}}^{(\mathrm{O})} \right) -\frac{\partial}{\partial E} \left(\tau_b \left\langle \frac{dE}{dt} \right\rangle \overline{{F_0}}^{(\mathrm{O})} \right) \\ &+ \frac{\partial^2}{\partial P_\phi^2} \left(\tau_b D_{P_\phi P_\phi} \overline{{F_0}}^{(\mathrm{O})} \right) + \frac{\partial^2}{\partial E^2} \left(\tau_b D_{EE} \overline{{F_0}}^{(\mathrm{O})} \right) \\
&+
2\frac{\partial^2}{\partial P_\phi\,\partial E}
\left(
\tau_b D_{P_\phi E}\,\overline{F_0}^{(\mathrm{O})}
\right)\Bigg ) +\overline{{C}}_{S}^{(\mathrm{O})} +\overline{{S}}_{S}^{(\mathrm{O})}\, .
\end{aligned}
\end{equation}
% In Eq.\eqref{eq:6}, the drift coefficients \(\left\langle dP_\phi/dt \right\rangle\) and\(\left\langle dE/dt \right\rangle\) represent the equilibrium, orbit-averaged rates of change of the constants of motion induced by fluctuations. The associated broadening in \((P_\phi,E)\) space is captured by the diffusion coefficients \(D_{P_\phi P_\phi}\) and \(D_{EE}\) and in the present implementation only its diagonal components are retained.
External particle and/or energy injection (e.g., from auxiliary heating or fueling) is represented by the orbit-averaged source term \(\overline{{S}}_{S}^{(\mathrm{O})}\), which sets the prescribed drive of the distribution. Collisional relaxation is described by an orbit-averaged Fokker-Planck operator analogue to the fluctuation induced one that in conservative can be written as:
\begin{equation}
\begin{aligned}
\overline{C}_{S}^{(\mathrm O)}
={}&
\frac{1}{\tau_b}
\Bigg[
-\frac{\partial}{\partial P_\phi}
\left(
\tau_b
\left\langle \frac{dP_\phi}{dt} \right\rangle_c
\overline F_0^{(\mathrm O)}
\right)
\\
&-\frac{\partial}{\partial E}
\left(
\tau_b
\left\langle \frac{dE}{dt} \right\rangle_c
\overline F_0^{(\mathrm O)}
\right)
-\frac{\partial}{\partial \mu}
\left(
\tau_b
\left\langle \frac{d\mu}{dt} \right\rangle_c
\overline F_0^{(\mathrm O)}
\right)
\\
&+
\sum_{a,b \in P_\phi, E, \mu}
\frac{\partial^2}{\partial I^a\partial I^b}
\left(
\tau_b D_{ab}^{(c)}
\overline F_0^{(\mathrm O)}
\right)
\Bigg].
\end{aligned}
\end{equation}
The collisional moments can be obtained within ATEP from a specified collision operator by transforming its drift and diffusion coefficients consistently and then performing the orbit average. A first version of this approach as been implemented in \cite{Meng_2024}. Alternatively, collisional increments may be samples  using Hagis built-in collision operator to construct the transition probabilities and an extension for a fully consistent treatment of sinks and sources~\cite{Sterkl2026}.

\begin{figure}[!htbp]
\centering
\includegraphics[width=0.98\linewidth]{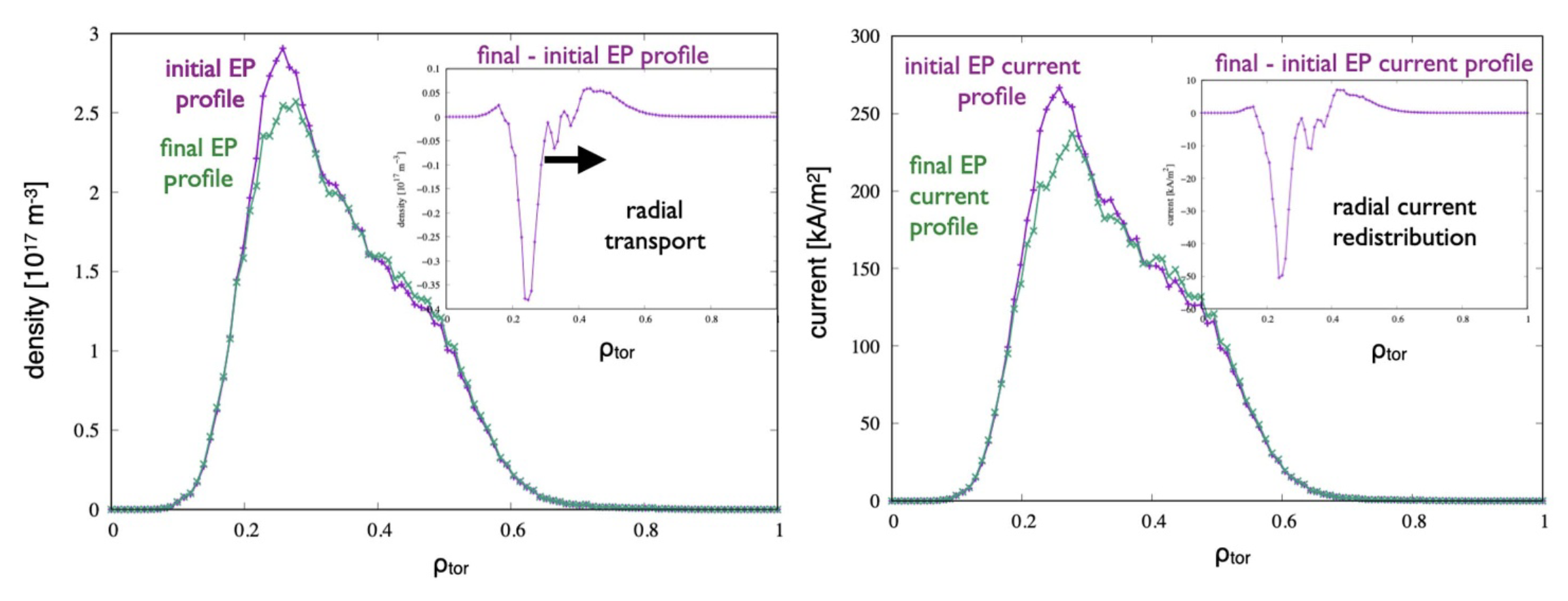}
\caption{Radial profiles of energetic hydrogen density (left) and current density (right) for the ITER off-off-axis neutral beam configuration (\#100015/1). The initial profiles obtained from NEMO/SPOT (purple) are compared with those obtained after 700 ms of PSZS evolution (green), using a fixed fluctuation amplitude of $\delta B/B_0=10^{-5}$. The insets show the differences between the final and initial density and current profiles. Reproduced from Fig.~7 of Ref.~\cite{Lauber_2024}.}
\label{fig:atep_fixed_amplitude_profiles}
\end{figure}

Within ATEP, the fluctuation-induced fluxes can be evaluated consistently with different levels of reduced description. In the simplest ATEP model, the fluctuation-induced transport coefficients are computed from a prescribed spectrum whose amplitude can vary with time. The amplitude can be specified using a simple linear saturation rule or inferred from experimental measurements~\cite{Lauber_2024}, with a constant amplitude as a special case. A simple application of ATEP in the constant-amplitude limit was presented in Ref.~\cite{Lauber_2024} and is illustrated in Fig.~\ref{fig:atep_fixed_amplitude_profiles}.

% As discussed in Sec.~\ref{sec:org3605332}, the PSZS transport workflow advances the Zonal State by computing fluctuation-induced fluxes in the actions space. This workflow can already be closed at fixed fluctuation amplitude, providing a reduced model that is sufficient for transport studies and for the interpretation of experimental results.
To account for feedback from EP redistribution, ATEP can evolve the total fluctuation energy $W(t)=\sum_k W_k(t)$ according to
\begin{equation}
\label{eq:atep_wave_particle_balance}
\frac{d}{dt}\left(E_p + \sum_k W_k\right)
= -2 \sum_k \gamma_{d,k} W_k .
\end{equation}
Here, $E_p$ is the kinetic energy of the EP distribution and $\gamma_{d,k}$ is the linear damping rate of mode $k$ supplied by the EP workflow.
This equation describes the energy balance of the wave--particle subsystem, with sources, collisions and boundary losses treated separately.
The global plasma energy balance on the energy confinement time scale would also have to account for these contributions.

For a multimode spectrum, this balance alone does not determine how the total fluctuation energy is partitioned among modes.
In the present simple ATEP closure, we assume a fixed spectral shape, $W_k(t)=a_k W(t)$, with constant weights satisfying $\sum_k a_k=1$, and neglect nonlinear changes in mode structure.
EP redistribution thus feeds back on the overall fluctuation level and the associated transport coefficients.
In the single-mode limit, this treatment is analogous to that of HAGIS~\cite{Pinches1998}.
For multiple modes, however, the evolving PSZS may reduce the EP drive at some resonances and enhance it at others, stabilizing some modes and destabilizing others.
Fixed spectral weights preclude such differential growth and decay.

A natural extension for future work would be to evaluate the power $\mathcal{P}_{\mathrm{EP},k}$ transferred from the EPs to each mode $k$ separately, as in multimode HAGIS, and evolve the individual mode energies according to
\[
  \frac{dW_k}{dt}=\mathcal{P}_{\mathrm{EP},k}-2\gamma_{d,k}W_k .
\]
With sources, collisions and boundary losses treated separately, the total power transferred from the EPs to the waves satisfies $\sum_k\mathcal{P}_{\mathrm{EP},k}=-(dE_p/dt)_{\mathrm{wave}}$.
Summing the mode equations and using this identity recovers the wave--particle balance in Eq.~\eqref{eq:atep_wave_particle_balance}, even when the spectral weights vary.
Table~\ref{tab:atep_fluctuation_closures} compares the feedback retained by these closures with that of the Dyson--Schr\"odinger model~\cite{zonca_2021}.

\begin{table}[htbp]
\centering
\caption{Fluctuation closures and their treatment of EP feedback. The first two are used in ATEP. The third is a proposed extension, and the fourth provides a nonlinear reference.}
\label{tab:atep_fluctuation_closures}
\medskip
\small
\renewcommand{\arraystretch}{1.2}
\begin{tabular}{@{}p{0.38\linewidth}@{\hspace{0.04\linewidth}}p{0.58\linewidth}@{}}
\hline
\textbf{Fluctuation closure} & \textbf{Retained dynamics} \\
\hline
Prescribed fluctuation amplitudes &
The amplitudes may vary in time but do not respond dynamically to EP redistribution. \\[3pt]
Energy balance at fixed spectral shape &
EP redistribution modifies the total fluctuation energy while each mode retains a fixed share. \\[3pt]
Separate energy equation for each mode &
Each mode grows or decays according to its own drive and damping, allowing the spectral weights to change. \\[3pt]
Dyson--Schr\"odinger model &
Nonlinear evolution couples wave amplitude, phase and radial structure to the resonant particle response. \\
\hline
\end{tabular}
\end{table}

In Sec.~\ref{sec:org44c959f}, we introduced the concept of a hierarchical description of PSZS transport. At the quasilinear level of the hierarchy, ATEP can be used to construct a proper quasilinear limit of the PSZS fluxes. Following the formulation of Ref.~\cite{chen1999theory}, the fluctuation-induced response is written in terms of transport coefficients in action space, obtained from the orbit- and phase-averaged particle displacements weighted by the appropriate the autocorrelation time, as shown in Appendix~\ref{sec:appendix-quasi-linear-fluxes}. This reduced description retains the resonant structure of the wave-particle interaction while replacing the full transition map by local quasilinear fluxes.

% Figure~\ref{fig:ql_flux_divergence} compares the divergence of the fluctuation-induced fluxes in action space for the ATEP Fokker--Planck approach and the quasilinear limit of the PSZS equation.
%
% \begin{figure}[!t]
% \centering
% % \includegraphics[width=0.9\textwidth]{ql_flux_divergence.pdf}
%
% % Blank placeholder instead of missing image
% \fbox{%
%   \rule{0pt}{0.5\textwidth}%
%   \rule{0.9\textwidth}{0pt}%
% }
% \caption{\label{fig:ql_flux_divergence}
% Comparison of the divergence of the fluctuation-induced fluxes in action space computed within ATEP using two reduced descriptions. Left: result obtained with the ATEP Fokker-Planck approach described above. Right: the same quantity obtained within ATEP using the quasilinear limit of the PSZS equation.}
% \end{figure}

More generally, several other reduced models can be implemented within the same framework, including closures based on phenomenological estimates, mixing-length arguments, and related prescriptions. Some of these models will be described in a separate companion paper. In this sense, ATEP provides a standalone testbed for verifying reduced transport models against PSZS diagnostics and higher-fidelity simulations.

The ATEP workflow has been migrated to the MUSCLE3 coupling framework~\cite{Veen2020}, which coordinates data exchange among modules for equilibrium reconstruction, linear stability, orbit following, neutral-beam deposition, fusion reactions, and reduced EP transport. These modules can run as a stand-alone workflow or as part of an integrated transport simulation. The IMAS-based EP-Stability workflow already uses equilibrium and profile data from transport calculations, including ITER scenarios generated with JINTRAC, and MUSCLE3 has been used to couple external modules to JINTRAC.  In a two-way coupling, the transport solver would supply updated equilibria, background profiles, and EP sources, while ATEP would evolve the EP distribution in constants-of-motion space and return the updated distribution, its moments, or effective EP transport coefficients~\cite{Lauber_2024}. This exchange would allow predictive simulations to capture how Alfv\'enic redistribution changes fast-ion heating profiles and how the evolving background plasma feeds back on Alfv\'enic stability and EP confinement.
% \subsubsection{ORB5 ATEP comparison (?)}
% \label{sec:org4175986}
\section{Conclusions}
\label{sec:org4d9a190}
In this work, building on the PSZS transport formulation~\cite{falessi2019} and its formalization within the ZS framework~\cite{Falessi_2023_njp}, we have connected the governing equations to numerical diagnostics and reduced models for EP transport. The resulting hierarchy spans fully nonlinear gyrokinetics, Dyson-Schr\"odinger dynamics, quasilinear and prescribed-saturation closures. Each level describes the evolution of PSZS, providing a common basis for assessing the reduced models.

We introduced a general marker-based diagnostic for reconstructing the orbit-averaged distribution in constants-of-motion space from particle-in-cell simulations. Because the PSZS retain both mesoscopic and macroscopic modifications of the particle distribution, implementing this diagnostic in nonlinear gyrokinetic codes enables a stringent benchmark of their predictions for resonant particle redistribution and its consequences for long-time transport. In HMGC and GTC, we verified the governing balance by comparing the measured PSZS time derivative with the negative divergence of the phase-space fluxes. In ORB5, we showed how to define an evolving control variate. EPCoM enables codes to start from the same orbit-averaged distribution and compare where, in which direction, and by how much particles are redistributed in phase space. The agreement between GTC and XTOR-K at BAE saturation demonstrates this benchmark across two different numerical descriptions.

The comparison of the EP drive maps in Fig.~\ref{fig:epcom_drive_map}
illustrates a central physical motivation for the PSZS formulation.
At fixed $n$ and $\omega$, the distribution at BAE saturation exhibits
a local reduction and even reversal of the drive along the dominant
$p=3$ resonance, accompanied by enhanced drive in neighboring regions
of phase space.
This demonstrates how nonlinear particle redistribution modifies
the resonant gradients driving the fluctuations, highlighting the
need for the self-consistent evolution of PSZS and fluctuations.
A quantitative assessment of the resulting change in linear stability
requires a new stability calculation using the evolved distribution.

ATEP extend this framework to transport time scales by evolving the PSZS with finite-time transition-matrix and reduced local closures, including sources, collisions, and fluctuation-amplitude prescriptions. Together with EPCoM, it establishes the basis for testing reduced predictions against nonlinear simulations initialized from the same orbit-averaged distribution. Future work will focus on systematic benchmarking, improving fluctuation closures, and integrating the framework into coupled transport workflows.
\bibliographystyle{plain}
\bibliography{updatedbib}

\newpage
\appendix

\section{Derivation of the Quasi-Linear PSZS Fluxes}
\label{sec:appendix-quasi-linear-fluxes}
Consider a fixed, time-independent axisymmetric reference equilibrium. Consistently with previous sections and for the sake of simplifying the notation used in this Appendix, introduce the coarse-grained average on unperturbed orbits $\mathcal A H\equiv [\overline{H_z}^{(O)}]_S=[\mathsf{P}_{O}H]_S$, where $\mathsf{P}_{O}$ is the projection operator defined in Sec.~\ref{sec:org44c959f}. We also define $\mathcal Q \equiv \overline C_S^{(O)}+\overline S_S^{(O)}$ and $f(I,t)\equiv \overline{F_0}^{(O)}$ where $I\equiv (P_\phi,\mathcal E,\mu)$. Repeated indices $a,b$ run over $P_\phi,\mathcal E$ while derivatives hold the other invariants and the reference equilibrium orbit fixed. As outlined in Sec.~\ref{sec:org03f4a07}, the entire theory can be rewritten using any set of phase-space coordinates. In particular, an equivalent formulation may be obtained using a pitch coordinate \(\Lambda \equiv \mu B_0/\mathcal{E}\) in place of \(\mu\), as done in the ATEP implementation, provided that the distribution function, phase-space measure, fluxes, and transport coefficients are transformed consistently under the corresponding change of coordinates. Furthermore, the chain rule should be properly applied noting that, e.g., derivatives at constant $\mu$ will automatically generate partial derivatives with respect to $\Lambda$ when the pitch angle variable is used instead of $\mu$.

Consistently with the convenient notation just introduced, the governing equation describing PSZS transport can be written as:
\begin{equation} \partial_t f+\frac{1}{\tau_b}\partial_{I^a}\mathcal F^a=\mathcal Q, \qquad \mathcal F^a=\mathcal A(\tau_b\delta\dot I^a\delta F).
 \label{eq:clean-balance}
\end{equation}
Equation~\eqref{eq:clean-balance} is a dynamical equation for the PSZS.
The projection $\mathcal A$ involves a toroidal average, an orbit average and a spatio-temporal filter, none of which requires random wave phases.
The random-phase approximation enters only when we close the flux $\mathcal F^a$ in the quasilinear limit.

Consistently with Ref. \cite{Falessi_2023_njp}, write $F=f+\delta F$, with $\mathcal A\delta F=0$ and $\mathcal L_0 f=0$, where $\mathcal L_0=\dot Z_0\cdot\partial_Z$.  Assume weak fluctuations, $\delta F/f=O(\epsilon)$ and $\delta\dot I^a\partial_{I^a}f=O(\epsilon\omega f)$, while the background evolution, sources, collisions, and nonlinear fluctuation term are $O(\epsilon^2\omega f)$. Subtracting the projected kinetic equation from the full equation then gives, to first order,
\begin{equation} (\partial_t+\mathcal L_0)\delta F =-\delta\dot I^b\partial_{I^b}f.
 \label{eq:clean-linear-response}
\end{equation}
Imposing causality constraints,
\begin{equation} \delta F(Z,t)=-\lim_{\eta\to0^+}\int_0^\infty\mathrm{d} s\,e^{-\eta s} \delta\dot I^b(Z_0(t-s;Z,t),t-s)\partial_{I^b}f(I,t-s).
 \label{eq:clean-causal-response}
\end{equation}
Here $Z_0(t';Z,t)$ is the point at time $t'\leq t$ on the unperturbed trajectory that passes through $Z$ at time $t$, so that $Z_0(t;Z,t)=Z$. The lag is $s=t-t'\geq 0$, and the invariants $I$ are constant along this trajectory.
% where the integration along the umperturbed characteristics is described by $Z_0(t';Z,t)$, with \(t' < 0\) a time-like variable parameterizing the unperturbed trajectory, and \(Z_0(t' = 0; Z,t) = Z\) by definition.
In Eq.~\eqref{eq:clean-causal-response}, $e^{-\eta s}$ regularizes the retarded integral for $\eta>0$~\cite{chen1999theory}.
We take $\eta\to0^+$ after integration. The causal regulator $\eta$ is distinct from the physical decorrelation rate $\tau_c^{-1}$.

To construct the quasilinear closure~\cite{Vedenov1961,Drummond1962,chen1999theory}, we introduce a statistical average $\mathcal P$ over unresolved wave phases.
We take $\mathcal P f=f$ and $\mathcal P\delta F=\mathcal P\delta\dot I^a=0$ to first order.
With $\langle H\rangle_{\rm ql}\equiv\mathcal A(\mathcal P H)$, the flux becomes
\begin{align}
\mathcal F^a(I,t)
&=-\tau_b\lim_{\eta\to0^+}\int_0^\infty
  \mathrm{d}s\,e^{-\eta s}\,R^{ab}(I,t,s)\,
  \partial_{I^b}f(I,t-s),
\label{eq:clean-memory-flux}\\
R^{ab}(I,t,s)
&\equiv \left\langle
  \delta\dot I^a(Z,t)\,
  \delta\dot I^b\bigl(Z_0(t-s;Z,t),t-s\bigr)
  \right\rangle_{\rm ql}.
\nonumber
\end{align}

% \begin{align}
% \mathcal F^a(I,t)
% &=-\tau_b\int_0^\infty \mathrm{d}s\,
%   R^{ab}(I,t,s)\,\partial_{I^b}f(I,t-s),
% \label{eq:clean-memory-flux}\\
% R^{ab}(I,t,s)
% &\equiv \left\langle
%   \delta\dot I^a(Z,t)\,
%   \delta\dot I^b\bigl(Z_0(t-s;Z,t),t-s\bigr)
%   \right\rangle_{\rm ql}.
% \nonumber
% \end{align}

% \begin{align}
% R^{ab}(t,s)&\equiv \langle\delta\dot I^a(t)\delta\dot I^b(t-s)\rangle_{\rm ql},\nonumber\\
% \mathcal F^a(t)&=-\tau_b\int_0^\infty\mathrm{d} s\, R^{ab}(t,s)\partial_{I^b}f(I,t-s).
%  \label{eq:clean-memory-flux}
% \end{align}
Assume local stationarity over a correlation time $\tau_c$, with
$\tau_c \ll t_{\rm trap} \ll t_{\rm tr}$
% $\tau_c\ll t_{\rm tr},t_{\rm trap}$
and $|\delta\dot I^a|\tau_c\ll\Delta I^a$, where $\Delta I^a$ is the characteristic scale of variation of the slowly evolving plasma equilibrium in action space; and, $t_{tr}$ is the characteristic transport time scale. Choose the slow averaging interval so that $\max(\omega^{-1},\tau_b,\tau_c)\ll\Delta t\ll t_{\rm tr}$. We can now expand the gradient in the memory integral obtaining:
\begin{align}
\partial_{I^b}f(I,t-s)
&=\partial_{I^b}f(I,t)
  -s\,\partial_t\partial_{I^b}f(I,t)+\cdots,
\nonumber\\
\mathcal F^a(I,t)
&\simeq -\tau_b K^{ab}(I,t)\,\partial_{I^b}f(I,t),
\label{eq:clean-markov-flux}\\
K^{ab}(I,t)
&=\lim_{\eta\to0^+}K_\eta^{ab}(I,t), \nonumber\\
K_\eta^{ab}(I,t)
&\equiv\int_0^\infty \mathrm{d}s\,e^{-\eta s}\,R^{ab}(I,t,s).
\nonumber
\end{align}

% \begin{align}
% \partial_{I^b}f(I,t-s)
% &=\partial_{I^b}f(I,t)
%   -s\,\partial_t\partial_{I^b}f(I,t)+\cdots,
% \nonumber\\
% K^{ab}(I,t)
% &=\int_0^\infty \mathrm{d}s\,R^{ab}(I,t,s),
% \nonumber\\
% \mathcal F^a(I,t)
% &\simeq -\tau_b K^{ab}(I,t)\,\partial_{I^b}f(I,t).
% \label{eq:clean-markov-flux}
    % \end{align}

% \begin{align} \partial_{I^b}f(I,t-s) &=\partial_{I^b}f(I,t)-s\partial_t\partial_{I^b}f(I,t)+\cdots,\nonumber\\ K^{ab}(I,t)&=\int_0^\infty\mathrm{d} s\,R^{ab}(t,s),\qquad \mathcal F^a\simeq-\tau_bK^{ab}\partial_{I^b}f.
%  \label{eq:clean-markov-flux}
% \end{align}
% For finite absolute lag moments, the omitted memory term is of relative order $\tau_c/t_{\rm tr}$ on the characteristic flux scale.
In order to evaluate $K$ explicitely we introduce the following harmonic decomposition:
\begin{equation} \delta\dot I^a(t)=\operatorname{Re}\sum_{\boldsymbol\ell,j} V^a_{\boldsymbol\ell j}e^{-i\Delta\omega_{\boldsymbol\ell j}t}, \qquad \Delta\omega_{\boldsymbol\ell j} =\omega_j-\boldsymbol\ell\cdot\boldsymbol\Omega(I).
 \label{eq:clean-harmonics}
\end{equation}

The frequencies $\boldsymbol\Omega$ are those of the unperturbed orbit.
We now invoke the random-phase approximation to evaluate the correlation in Eq.~\eqref{eq:clean-memory-flux}.
We take the wave phases to be uniformly distributed and assume that cross terms between distinct harmonics vanish under the quasilinear average.
The relative phase between components $a$ and $b$ of the same harmonic is retained in $C^{ab}_{\boldsymbol\ell j}\equiv\mathcal P(V^a_{\boldsymbol\ell j}V^{b*}_{\boldsymbol\ell j})$.
We thus obtain
\begin{align}
R^{ab}(I,t,s)
&=\frac12\mathcal A\!\left[
  \sum_{\boldsymbol\ell,j}
  \operatorname{Re}\!\left(
    C^{ab}_{\boldsymbol\ell j}e^{-i\Delta\omega_{\boldsymbol\ell j}s}
  \right)\right],
\nonumber\\
K^{ab}_\eta(I,t)
&=\frac12\mathcal A\!\left[
  \sum_{\boldsymbol\ell,j}
  \operatorname{Re}\left(
    \frac{C^{ab}_{\boldsymbol\ell j}}{\eta+i\Delta\omega_{\boldsymbol\ell j}}
  \right)\right],
\nonumber\\
K^{ab}(I,t)
&=\lim_{\eta\to0^+}K^{ab}_\eta(I,t).
\label{eq:clean-spectral-kernel}
\end{align}

% \begin{align} R^{ab}(t,s)&=\frac12\mathcal A\!\left[ \sum_{\boldsymbol\ell,j}\operatorname{Re} \left(C^{ab}_{\boldsymbol\ell j} e^{-i\Delta\omega_{\boldsymbol\ell j}s}\right)\right],\nonumber\\ K^{ab}_\eta&=\frac12\mathcal A\!\left[ \sum_{\boldsymbol\ell,j}\operatorname{Re} \frac{C^{ab}_{\boldsymbol\ell j}} {\eta+i\Delta\omega_{\boldsymbol\ell j}}\right], \qquad K^{ab}=\lim_{\eta\to0^+}K^{ab}_\eta.
%  \label{eq:clean-spectral-kernel}
% \end{align}
Since $C^{ba}_{\boldsymbol\ell j}=(C^{ab}_{\boldsymbol\ell j})^*$, the parts of $K_\eta^{ab}$ symmetric and antisymmetric under $a\leftrightarrow b$ are, respectively,
\begin{align} K_{S,\eta}^{ab}&=\frac12\mathcal A\!\left[ \sum_{\boldsymbol\ell,j}\operatorname{Re}(C^{ab}_{\boldsymbol\ell j}) \frac{\eta}{\eta^2+\Delta\omega_{\boldsymbol\ell j}^2}\right],\nonumber\\ K_{A,\eta}^{ab}&=\frac12\mathcal A\!\left[ \sum_{\boldsymbol\ell,j}\operatorname{Im}(C^{ab}_{\boldsymbol\ell j}) \frac{\Delta\omega_{\boldsymbol\ell j}} {\eta^2+\Delta\omega_{\boldsymbol\ell j}^2}\right].
 \label{eq:clean-symmetric-split}
\end{align}
In the sense of distributions, the resonant factor in $K_{S,\eta}^{ab}$ satisfies
\[
  \lim_{\eta\to0^+}\frac{\eta}{\eta^2+\Delta\omega^2}
  =\pi\delta(\Delta\omega),
\]
whereas the corresponding factor in $K_{A,\eta}^{ab}$ tends to the Cauchy principal value of $1/\Delta\omega$.
The Lorentzian in Eq.~\eqref{eq:clean-symmetric-split} therefore represents the causal prescription of Eq.~\eqref{eq:clean-causal-response}. Its width vanishes as $\eta\to0^+$, so it does not model resonance broadening.

Physical resonance broadening would instead enter through the correlation $R^{ab}$ in Eq.~\eqref{eq:clean-memory-flux}.
For example, collisional scattering or nonlinear changes in particle orbits can alter the phase accumulated along a trajectory and broaden the resonance.
The Dyson--Schr\"odinger model discussed in Sec.~\ref{sec:org44c959f} provides a framework for retaining the nonlinear modification of the resonant particle response~\cite{zonca_2021}.

With $D_{\rm ql}^{ab}\equiv K_S^{ab}$, the resulting general QL flux is
\begin{equation} \mathcal F^a_{\rm ql}=-\tau_b \left(D_{\rm ql}^{ab}+K_A^{ab}\right)\partial_{I^b}f.
 \label{eq:clean-ql-flux}
\end{equation} Substitution into the PSZS transport equation, Eq. \eqref{eq:clean-balance} gives:
\begin{equation}
\partial_t f=\mathcal Q+ \frac1{\tau_b}\partial_{I^a} \left[\tau_b\left(D_{\rm ql}^{ab}+K_A^{ab}\right) \partial_{I^b}f\right],
\label{eq:clean-ql-balance}
\end{equation}
where:
\begin{align}
\mathcal F^{P_\phi}_{\rm ql} &=-\tau_b\left(D_{\rm ql}^{P_\phi P_\phi}\partial_{P_\phi}f +\left(D_{\rm ql}^{P_\phi\mathcal E}+K_A^{P_\phi\mathcal E}\right) \partial_{\mathcal E}f\right),\\
\mathcal F^{\mathcal E}_{\rm ql} &=-\tau_b\left(\left(D_{\rm ql}^{P_\phi\mathcal E}-K_A^{P_\phi\mathcal E}\right) \partial_{P_\phi}f +D_{\rm ql}^{\mathcal E\mathcal E}\partial_{\mathcal E}f\right).
\label{eq:clean-component-fluxes}
\end{align}
Here $D_{\rm ql}^{P_\phi\mathcal E}=D_{\rm ql}^{\mathcal E P_\phi}$, $K_A^{\mathcal E P_\phi}=-K_A^{P_\phi\mathcal E}$, and the diagonal entries of $K_A$ vanish \cite{chen1999theory}. 

\end{document}